\PassOptionsToPackage{unicode}{hyperref}
\PassOptionsToPackage{hyphens}{url}
\PassOptionsToPackage{dvipsnames,svgnames,x11names}{xcolor}
\documentclass[11pt]{article}

\usepackage{bm}
\usepackage{algorithm}
\usepackage{algpseudocode}
\newtheorem{theorem}{Theorem}
\usepackage{rotating}
\newtheorem{appendixlemma}{Lemma}

\usepackage{amsmath,amssymb}
\usepackage{iftex}
\ifPDFTeX
  \usepackage[T1]{fontenc}
  \usepackage[utf8]{inputenc}
  \usepackage{textcomp} % provide euro and other symbols
\else % if luatex or xetex
  \usepackage{unicode-math}
  \defaultfontfeatures{Scale=MatchLowercase}
  \defaultfontfeatures[\rmfamily]{Ligatures=TeX,Scale=1}
\fi
\usepackage{lmodern}
\ifPDFTeX\else
\fi
\IfFileExists{upquote.sty}{\usepackage{upquote}}{}
\IfFileExists{microtype.sty}{% use microtype if available
  \usepackage[]{microtype}
  \UseMicrotypeSet[protrusion]{basicmath} % disable protrusion for tt fonts
}{}
\makeatletter
\@ifundefined{KOMAClassName}{% if non-KOMA class
  \IfFileExists{parskip.sty}{%
    \usepackage{parskip}
  }{% else
    \setlength{\parindent}{0pt}
    \setlength{\parskip}{6pt plus 2pt minus 1pt}}
}{% if KOMA class
  \KOMAoptions{parskip=half}}
\makeatother
\usepackage{xcolor}
\makeatletter
\ifx\paragraph\undefined\else
  \let\oldparagraph\paragraph
  \renewcommand{\paragraph}{
    \@ifstar
      \xxxParagraphStar
      \xxxParagraphNoStar
  }
  \newcommand{\xxxParagraphStar}[1]{\oldparagraph*{#1}\mbox{}}
  \newcommand{\xxxParagraphNoStar}[1]{\oldparagraph{#1}\mbox{}}
\fi
\ifx\subparagraph\undefined\else
  \let\oldsubparagraph\subparagraph
  \renewcommand{\subparagraph}{
    \@ifstar
      \xxxSubParagraphStar
      \xxxSubParagraphNoStar
  }
  \newcommand{\xxxSubParagraphStar}[1]{\oldsubparagraph*{#1}\mbox{}}
  \newcommand{\xxxSubParagraphNoStar}[1]{\oldsubparagraph{#1}\mbox{}}
\fi
\makeatother

\usepackage{longtable,booktabs,array}
\usepackage{calc} % for calculating minipage widths
\usepackage{etoolbox}
\makeatletter
\patchcmd\longtable{\par}{\if@noskipsec\mbox{}\fi\par}{}{}
\makeatother
\IfFileExists{footnotehyper.sty}{\usepackage{footnotehyper}}{\usepackage{footnote}}
\makesavenoteenv{longtable}
\usepackage{graphicx}
\makeatletter
\def\maxwidth{\ifdim\Gin@nat@width>\linewidth\linewidth\else\Gin@nat@width\fi}
\def\maxheight{\ifdim\Gin@nat@height>\textheight\textheight\else\Gin@nat@height\fi}
\makeatother
\setkeys{Gin}{width=\maxwidth,height=\maxheight,keepaspectratio}
\makeatletter
\def\fps@figure{htbp}
\makeatother

\makeatletter
\@ifpackageloaded{caption}{}{\usepackage{caption}}
\AtBeginDocument{%
\ifdefined\contentsname
  \renewcommand*\contentsname{Table of contents}
\else
  \newcommand\contentsname{Table of contents}
\fi
\ifdefined\listfigurename
  \renewcommand*\listfigurename{List of Figures}
\else
  \newcommand\listfigurename{List of Figures}
\fi
\ifdefined\listtablename
  \renewcommand*\listtablename{List of Tables}
\else
  \newcommand\listtablename{List of Tables}
\fi
\ifdefined\figurename
  \renewcommand*\figurename{Figure}
\else
  \newcommand\figurename{Figure}
\fi
\ifdefined\tablename
  \renewcommand*\tablename{Table}
\else
  \newcommand\tablename{Table}
\fi
}
\@ifpackageloaded{float}{}{\usepackage{float}}
\floatstyle{ruled}
\@ifundefined{c@chapter}{\newfloat{codelisting}{h}{lop}}{\newfloat{codelisting}{h}{lop}[chapter]}
\floatname{codelisting}{Listing}

\makeatother
\makeatletter
\@ifpackageloaded{caption}{}{\usepackage{caption}}
\@ifpackageloaded{subcaption}{}{\usepackage{subcaption}}
\makeatother

\ifLuaTeX
  \usepackage{selnolig}  % disable illegal ligatures
\fi
\usepackage[]{natbib}
\usepackage{bookmark}

\IfFileExists{xurl.sty}{\usepackage{xurl}}{} % add URL line breaks if available
\hypersetup{
  pdftitle={Finite Mixtures of Expectile Regression Models},
  pdfkeywords={Expectile regression; Finite mixture model; EM algorithm; Penalized likelihood; Model selection},
  colorlinks=true,
  linkcolor={blue},
  filecolor={Maroon},
  citecolor={Blue},
  urlcolor={Blue},
  pdfcreator={LaTeX via pandoc}}

\date{}

\newcommand{\anon}{1}

\begin{document}

\def\spacingset#1{\renewcommand{\baselinestretch}%
{#1}\small\normalsize} \spacingset{1}

%%%%%%%%%%%%%%%%%%%%%%%%%%%%%%%%%%%%%%%%%%%%%%%%%%%%%%%%%%%%%%%%%%%%%%%%%%%%%%

\if1\anon
{

  \title{
  Finite Mixtures of Expectile Regression Models}
  \author{Junjiang Zhong\\
    School of Mathematics and Statistics,\\ Xiamen University of Technology, Xiamen, 361024, China\\
    and \\
    Feipeng Zhang \\
    School of Economics and Finance, \\Xi'an Jiaotong University, Xi'an, 710049, China\\
    and \\
    Weixin Yao\\
    Department of Statistics, \\
    University of California, Riverside, CA, 92521, USA\\
    and \\
    Yuan Yu\thanks{Corresponding author. Email: yuyuan@sdufe.edu.cn}\hspace{.2cm}
    \\
    School of Statistics and Mathematics, \\Shandong University of Finance and Economics, Jinan, 250014, China
    }

  \maketitle
} \fi

\if0\anon
{
  \bigskip
  \bigskip
  \bigskip
  \begin{center}
    {\LARGE\bf Title}
\end{center}
  \medskip
} \fi

\vspace*{-5mm}
\begin{abstract}

As a smooth alternative to quantile regression, expectile regression has become popular in many applications for modeling asymmetric and tail features of conditional distributions.  
However, most existing expectile regression models assume a single homogeneous population. 
To accommodate unobserved heterogeneity, we propose the finite mixture of expectile regressions, 
in which each latent component follows a linear expectile regression with component-specific coefficients and scale parameters. Using an asymmetric normal working likelihood with a bounded log-penalty on the mixing proportions, we develop a unified EM--iteratively reweighted least squares (EM--IRLS) algorithm for the mixing proportions and regression coefficients. The proposed procedure reduces to known-order estimation when the penalty vanishes and performs simultaneous estimation and component pruning when the penalty is positive. We establish fixed-order consistency and reduced-coordinate asymptotic normality with a misspecification-robust sandwich covariance estimator, and prove order-selection consistency under explicit tuning-rate conditions. Monte Carlo studies evaluate estimation accuracy, order recovery, misspecification robustness, out-of-sample expectile loss, and coverage probabilities. An empirical application to ethanol-fuel engine emissions demonstrates the practical utility of the methodology.
\end{abstract}

\noindent%
\spacingset{1.8} % DON'T change the spacing!

%\newpage
\section{Introduction}
\label{s:intro}

Many scientific and economic applications require modeling asymmetric or tail features of a conditional response distribution beyond the conditional mean. However, mean regression summarizes only central tendency and can obscure important covariate effects in the lower and upper tails, especially when the response distribution exhibits skewness, heteroscedasticity, or heavy tails. To this end,  quantile regression \citep{koenker1978} has become a central tool in modern statistics and econometrics. Although it is robust to outliers and can describe the entire conditional distribution, quantile regression  relies on a non-differentiable check loss, and hence  complicates its statistical inference. 
Alternatively, 
expectile regression proposed by \citet{neweyPowell1987} via minimizing a continuously differentiable asymmetric squared loss,  
can capture both tail probabilities and tail magnitudes while admitting straightforward computation. 
Moreover, expectiles have direct connections to both quantile \citep{yaoTong1996} and expected shortfall  \citep{taylor2008,kuan2009}. 
Most importantly, expectile-based value-at-risk is the unique coherent and elicitable law-invariant risk measure \citep{bellini2014,ziegel2016,zhang2023}. 
Due to these statistical and computational advantages, 
expectile regression has attracted growing attention across a wide range of applications, including semiparametric and nonparametric models
\citep{schnabelEilers2009,sobotkaKneib2012,xie2014,adam2022local,jiang2022single,zhang2026b},
dynamic tail-risk models \citep{zhang2017,zhang2025,cai2025assessing,zhang2026a},
and extreme expectile models
\citep{daouia2018estimation,daouia2020tail,girard2021extreme,girard2022nonparametric}.
However, these existing models assume a single homogeneous population governed by one conditional expectile surface. In practice, observations frequently arise from latent subpopulations with distinct conditional relationships.

To account for population heterogeneity, it is natural to consider finite mixture regression models. 
Most existing literature focuses on finite mixture mean regression and its variants \citep{mclachlanPeel2000,fruhwirth2006,huangYao2012,huangLiWang2013,baiYaoBoyer2012,yaoWeiYu2014,Yao2024},
as well as finite mixture quantile regression \citep{wuYao2016,tian2016class}. 
Recently, \citet{alfo2017finite} firstly proposed finite mixtures of expectile regressions through a discrete random-coefficient representation. \citet{furno2023tails} studied tail-oriented finite mixtures of expectile regression, 
which was extended 
by \citet{furno2025finite} to allow class probabilities for varying with the selected distributional level.   
However, these studies do not provide theoretical guarantees and statistical inference for finite mixtures of expectile regressions, 
nor do they address how to determine the number of mixture components with theoretical justification. 

The main purpose of this paper is to develop a unified methodological, computational and theoretical framework for finite mixtures of expectile regression (MixER). 
Developing this framework poses three main challenges.  
First, because expectile regression relies on an asymmetric squared loss, standard EM updates for mean or quantile regression mixtures are not directly applicable when jointly estimating mixing proportions, expectile regression coefficients, and component scales. 
Second, it is challenging to determine the number of components $K$, which is unknown in practice. 
Existing order-selection methods have notable limitations in standard mixture regression and could not be directly applicable in the context of MixER. 
%information criteria may overestimate $K$ \citep{leroux1992,roederWasserman1997}, likelihood-ratio tests exhibit nonstandard boundary asymptotics \citep{dacunha1999,keribin2000}, and $L_1$ penalties can fail to prune redundant components \citep{huang2017}. 
Lastly, 
statistical inference for MixER is nontrivial, 
because large-sample theory must account for both potential working-likelihood misspecification and the pointwise discontinuity in the second derivative of the asymmetric squared loss at zero residual. 

Our main contributions are summarized as follows. 
\begin{itemize}
    \item \emph{Model formulation:} 
    We introduce MixER for heterogeneous cross-sectional data, allowing conditional $\tau$-expectile intercepts, slopes, and error scales to vary across latent subpopulations.
    
    \item \emph{Unified EM--IRLS estimation and order selection:} 
    By combining the working likelihood of an asymmetric normal distribution (AND)  \citep{aigner1976,gerlach2022bayesian} 
    with a bounded log-penalty on the mixing proportions \citep{huang2017}, 
    we develop an EM--IRLS algorithm for simultaneous parameter estimation and exact component pruning  via sequential M-step updates. 
    
    \item \emph{Asymptotic theory:} 
    We establish fixed-order consistency and reduced-coordinate asymptotic normality via quasi-likelihood theory \citep{bollerslevWooldridge1992} with a misspecification-robust sandwich covariance estimator, and prove order-selection consistency under explicit tuning-rate conditions.
    
    \item \emph{Empirical validation:} 
    We evaluate finite-sample estimation, order recovery, misspecification robustness, covariate-only predictive expectile loss, and sandwich interval coverage in Monte Carlo experiments, and apply MixER to ethanol-fuel engine emissions data.
\end{itemize}

The remainder of the paper is organized as follows. Section~\ref{s:method} introduces the MixER specification, the unified EM--IRLS algorithm with BIC tuning for both selecting unknown $K$ and classification rules. 
Section~\ref{s:asymp} establishes the large-sample theory for fixed-order estimation and penalized order selection. Section~\ref{s:sim} reports the simulation studies, Section~\ref{s:real} presents the ethanol-fuel engine analysis, and Section~\ref{s:disc} concludes. Technical proofs are provided in Appendix~\ref{app:proofs}.

\section{Methodology}\label{s:method}

\subsection{Model Specification}\label{ss:model}

Let $\{(Y_i,\bm{x}_i):i=1,\ldots,n\}$ be independent observations with scalar
response $Y_i\in\mathbb{R}$ (with realized value $y_i$) and covariate vector $\bm{x}_i\in\mathbb{R}^{p}$,
whose first entry equals one to accommodate an intercept. Following the
standard finite mixture framework \citep{mclachlanPeel2000,fruhwirth2006}, we
account for unobserved population heterogeneity by introducing a latent class
indicator $Z_i\in\{1,\ldots,K\}$ for each observation with mixing probabilities
\begin{align*}
  P(Z_i=k)=\pi_k,\qquad \pi_k>0,\qquad \sum_{k=1}^{K}\pi_k=1,
\end{align*}
so that each observation belongs to one of $K$ homogeneous subpopulations.
Given $\tau\in(0,1)$,  
conditional on $Z_i=k$ and $\bm{x}_i$,  
we consider the linear expectile regression model 
\begin{align}
\label{eq:component-expectile}
  \mu_\tau\!\left(Y_i\mid \bm{x}_i,\,Z_i=k\right)=\bm{x}_i^{\top}\bm{\beta}_{k\tau}, 
\end{align}
\iffalse
 equivalently,
\begin{align}
\label{eq:component-model}
  Y_i=\bm{x}_i^{\top}\bm{\beta}_{k\tau}+e_{ik},
  \qquad \mu_\tau\!\left(e_{ik}\mid \bm{x}_i,\,Z_i=k\right)=0,
\end{align}
\fi
where the conditional
$\tau$-expectile is defined as the minimizer of the
asymmetric squared loss \citep{neweyPowell1987},
\begin{align}
\label{eq:expectile-def}
 \mu_\tau\!\left(Y_i\mid \bm{x}_i,\,Z_i=k\right)
  & =\arg\min_{y}\;
  \operatorname{E}
  \!\left[\Psi_\tau\!\left(Y-y\right)\mid \bm{x}_i,\,Z_i=k\right],
\end{align}
where $\Psi_\tau(u)
=\left|\tau-\mathbb{I}(u\le 0)\right|\,u^{2}$ is expectile loss function, 
and $\mathbb{I}(\cdot)$ is the indicator function. 
Note  that $\Psi_\tau(\cdot)$ reduces to ordinary
squared error when $\tau=1/2$ \citep{efron1991}. 
Thus, expectile regression is a generalization of the mean regression. 
Since
estimation focuses on a single expectile level at a time, we hereafter suppress $\tau$
in the subscript and write $\bm{\beta}_k=\bm{\beta}_{k\tau}$ 
with
$\bm{\beta}=(\bm{\beta}_{1}^{\top},\ldots,\bm{\beta}_{K}^{\top})^{\top}$. 

Importantly, \eqref{eq:component-expectile} specifies the conditional
$\tau$-expectile within each latent class, whereas the marginal conditional
distribution of $Y_i$ given $\bm{x}_i$ is a finite mixture across classes.
Because the expectile is a nonlinear functional of the distribution, the
marginal $\tau$-expectile is generally not a convex combination of the
component expectiles $\bm{x}_i^{\top}\bm{\beta}_{k}$. Analogously to finite
mixtures of quantile regressions \citep{wuYao2016}, this formulation
characterizes heterogeneous covariate effects across latent subpopulations
rather than imposing a single marginal expectile surface.

To estimate the model, we adopt a working likelihood based on the asymmetric
normal distribution (AND) of \cite{gerlach2022bayesian}. 
%\citep{aigner1976,neweyPowell1987,gerlach2016}. 
The zero-location AND density with asymmetry parameter $\tau$ and scale parameter $\sigma>0$ is
\begin{align}\label{eq:and-density}
  f(e\mid\sigma,\tau)
  &= C(\tau,\sigma)\,
    \exp\!\left\{-\frac{e^{2}}{\sigma^{2}}\,
    \left|\tau-\mathbb{I}(e\le 0)\right|\right\},\nonumber\\[-2pt]
  C(\tau,\sigma)&\triangleq
  \frac{2}{\sigma}\left[\sqrt{\frac{\pi}{1-\tau}}+\sqrt{\frac{\pi}{\tau}}\right]^{-1},
\end{align}
where $\pi$ in $C(\tau,\sigma)$ denotes the mathematical constant. 
%distinct from the mixing proportions $\pi_k$. 
The density \eqref{eq:and-density}
integrates to one and satisfies $E[\Psi_\tau(e)]=\sigma^{2}/2$ when
$e\sim\mathrm{AND}(0,\tau,\sigma)$, which yields the closed-form scale update
in Section~\ref{ss:em}. Crucially, for a given scale $\sigma$, minimizing the asymmetric squared loss
\eqref{eq:expectile-def} is equivalent to maximizing the AND working log-likelihood. 
Following \cite{gerlach2022bayesian}, the AND serves purely as a working
likelihood rather than a true error distribution assumption, so the resulting quasi-likelihood estimator remains valid under general error distributions (Section~\ref{s:asymp}).

Accordingly, model~\eqref{eq:component-expectile} 
can be equivalent to  a finite mixture of AND densities, 
where
$Y_i\mid\bm{x}_i$ has marginal conditional density
\begin{align}\label{eq:mixture-density}
  f(y_i\mid\bm{x}_i,\bm{\theta})
  =\sum_{k=1}^{K}\pi_k\,
   f_k\!\left(y_i\mid\bm{x}_i,\bm{\beta}_k,\sigma_k,\tau\right),
  \qquad i=1,\ldots,n,
\end{align}
with $\bm{\theta}=(\bm{\pi}^{\top},\bm{\beta}^{\top},\bm{\sigma}^{\top})^{\top}$,
$\bm{\pi}=(\pi_1,\ldots,\pi_K)^{\top}$, $\bm{\sigma}=(\sigma_1,\ldots,\sigma_K)^{\top}$,
and component densities
\begin{align}\label{eq:component-density}
  f_k\!\left(y_i\mid\bm{x}_i,\bm{\beta}_k,\sigma_k,\tau\right)
  &= f\!\left(y_i-\bm{x}_i^{\top}\bm{\beta}_k \,\middle|\, \sigma_k,\tau\right)
  \nonumber\\
  &= C(\tau,\sigma_k)\,
     \exp\!\left\{-\frac{\left(y_i-\bm{x}_i^{\top}\bm{\beta}_k\right)^{2}}{\sigma_k^{2}}\,
     \left|\tau-\mathbb{I}\!\left(y_i\le \bm{x}_i^{\top}\bm{\beta}_k\right)\right|\right\}.
\end{align}
The observed-data working log-likelihood is
\begin{align}\label{eq:loglik}
  \ell(\bm{\theta})
  =\sum_{i=1}^{n}\log\!\left\{\sum_{k=1}^{K}
   \pi_k\,f_k\!\left(y_i\mid\bm{x}_i,\bm{\beta}_k,\sigma_k,\tau\right)\right\}.
\end{align}
%We refer to \eqref{eq:mixture-density}-\eqref{eq:loglik} as the MixER model, which extends finite mixtures of quantile regressions \citep{wuYao2016} from the check loss to the continuously differentiable asymmetric squared loss via the AND working likelihood.

As with general finite mixture regression models, model \eqref{eq:mixture-density} is
identifiable only up to label permutation and requires nondegenerate covariate
support and distinct component parameters $(\bm{\beta}_k,\sigma_k)$
\citep{hennig2000,mclachlanPeel2000,wuYao2016}. To fix the labeling, we impose
an ordering constraint on the components, such as ordering the intercepts
$\beta_{1,1}<\cdots<\beta_{K,1}$, together with the support and
separation conditions in Section~\ref{s:asymp} and the Appendix~\ref{app:proofs}. Under these
conditions, $\bm{\theta}$ is identifiable, and $\bm{\beta}_{k}$ retains
its interpretation as the conditional $\tau$-expectile coefficient vector of
the corresponding latent subpopulation.

\subsection{EM-IRLS Estimation and Order Selection}\label{ss:em}

Because the observed-data working log-likelihood \eqref{eq:loglik} contains the
logarithm of a mixture sum, direct maximization is intractable. Moreover, the true number of components $K_0$ is typically unknown in practice and must be inferred
from the data. Starting from an upper bound $K=K_{\max}\ge K_0$, a redundant component is characterized by a zero mixing proportion ($\pi_k=0$). However, because the complete-data
log-likelihood depends on $\log\pi_k$ rather than $\pi_k$, its gradient with
respect to $\pi_k$ diverges as $\pi_k\to 0$ and dominates ordinary $L_1$-type
penalties, preventing exact sparsity \citep{huang2017}. 
To this end,  
we impose a bounded log-penalty on $\pi_k$ and propose the
penalized working log-likelihood
\begin{align}
\label{eq:penlik}
  \ell_p(\bm{\theta})
  =\ell(\bm{\theta})
  -n\lambda\sum_{k=1}^{K}\left\{\log(\epsilon_n+\pi_k)-\log\epsilon_n\right\},
\end{align}
where $\ell(\bm{\theta})$ is the observed-data working log-likelihood
\eqref{eq:loglik}, $\lambda\ge 0$ is a tuning parameter, and
$\epsilon_n=\min\{10^{-6},[n\log\{\max(n,3)\}]^{-1}\}$ is a positive sequence vanishing as $n\to \infty$ that satisfying Condition~(B3) in Section~\ref{s:asymp}, with $10^{-6}$ acting only as a finite-sample cap.
The penalty term $\log(\epsilon_n+\pi_k)-\log\epsilon_n$ increases strictly in $\pi_k$
and vanishes at $\pi_k=0$, allowing the mixing proportions of redundant components to be shrunk to zero
simultaneously with parameter estimation
\citep{huang2017,wang2023component,chen2023,qi2025component,budanova2025penalized}.

When $K=K_0$ is known in advance, setting $K=K_0$ and $\lambda=0$ reduces \eqref{eq:penlik} to
the unpenalized working log-likelihood \eqref{eq:loglik}. In this special case, all $K$ components remain active without pruning, and the iterative scheme below reduces directly to a standard EM--IRLS algorithm (combining EM with iteratively reweighted least squares) that preserves
the monotonic ascent property of EM \citep{mclachlanPeel2000}.

To accommodate both known and unknown $K_0$ in a unified framework, we introduce
latent class indicators $\mathcal{U}_i=(u_{i1},\ldots,u_{iK})^{\top}$ with
$u_{ik}=\mathbb{I}(Z_i=k)$ and $\sum_{k=1}^{K}u_{ik}=1$, and let $K_a$ denote the current number of active components (initialized at $K_a=K_{\max}$, with $K_{\max}=K$ prefixed). Given the current
parameter iterate $\bm{\theta}^{(t)}=(\bm{\pi}^{(t)},\bm{\beta}^{(t)},\bm{\sigma}^{(t)})$,
the algorithm alternates between the following E-step and M-step.

\medskip
\noindent\textbf{E-step.}
Because the penalty does not involve the latent indicators $\mathcal{U}_i$,
taking the conditional expectation leaves the posterior class probabilities
unchanged. For each observation $i=1,\ldots,n$ and active component $k=1,\ldots, K_a$, we
compute
\begin{align}\label{eq:estep}
  d_{ik}^{(t)}
  =\frac{\pi_k^{(t)}\,
    f_k\!\left(y_i\mid\bm{x}_i,\bm{\beta}_k^{(t)},\sigma_k^{(t)},\tau\right)}
   {\sum_{j=1}^{K}\pi_j^{(t)}\,
    f_j\!\left(y_i\mid\bm{x}_i,\bm{\beta}_j^{(t)},\sigma_j^{(t)},\tau\right)} .
\end{align}
By \eqref{eq:component-density} and
some algebra,  
the conditional expectation of the penalized
complete-data log-likelihood over the active components is
\begin{align}\label{eq:pen-Q}
  Q\!\left(\bm{\theta}\mid\bm{\theta}^{(t)}\right)
  ={}&\sum_{i=1}^{n}\sum_{k=1}^{K_a}
   d_{ik}^{(t)}\!\left[\log\pi_k-\tfrac12\log\sigma_k^{2}
   -\frac{1}{\sigma_k^{2}}\,
   \Psi_\tau\!\left(y_i-\bm{x}_i^{\top}\bm{\beta}_k\right)\right]\nonumber\\
   &\quad -n\lambda\sum_{k=1}^{K_a}\left\{\log(\epsilon_n+\pi_k)-\log\epsilon_n\right\}. 
\end{align}

\noindent\textbf{M-step.}
It needs to maximize $Q(\bm{\theta}\mid\bm{\theta}^{(t)})$ subject to
$\sum\limits_{k=1}^{K_a}\pi_k=1$. Because $\bm\pi$ separates additively from $\bm{\beta},\bm{\sigma}$ in \eqref{eq:pen-Q}, and the terms for $\bm{\beta}_k,\sigma_k$ separate across active components $k=1,\ldots,K_a$ with the $\bm{\beta}_k$-subproblem free of $\sigma_k$, the
maximization decouples into three sequential updates in the order
$\bm{\pi}\to\bm{\beta}\to\bm{\sigma}$, ensuring that each scale update is
evaluated at the updated regression coefficients.

\emph{(a) Mixing proportions.} 
By introducing a Lagrange multiplier $\gamma$ for
$\sum_{k=1}^{K_a}\pi_k=1$, 
it yields the score equations of $\pi_k$: 
\begin{align*}
  \frac{\sum_{i=1}^{n}d_{ik}^{(t)}}{\pi_k}
  -\frac{n\lambda}{\epsilon_n+\pi_k}-\gamma=0,
  \qquad k=1,\ldots,K_a.
\end{align*}
By \citet{huang2017}, 
substituting the small-$\epsilon_n$ approximation
$(\epsilon_n+\pi_k)^{-1}\simeq\pi_k^{-1}$ for active components yields
$\gamma\simeq n(1-\lambda K_a)$ and the closed-form thresholded update
\begin{align}\label{eq:pen-pi-update}
  \pi_k^{(t+1)}
  =\max\!\left\{0,\;
   \frac{1}{1-\lambda K_a}
   \left[\frac{1}{n}\sum_{i=1}^{n}d_{ik}^{(t)}-\lambda\right]\right\},
  \qquad k=1,\ldots,K_a,
\end{align}
with $\lambda K_a<1$ on the computational grid. When $\lambda>0$, any
component whose average posterior probability $n^{-1}\sum_{i=1}^{n}d_{ik}^{(t)}$
does not exceed $\lambda$, or whose updated weight falls below
$\max(10\epsilon_n,10^{-8})$, is pruned from the active set. The surviving
proportions are then renormalized to sum to one, $K_a$ is reduced accordingly.
%and candidate starts are compared via the exact penalized objective \eqref{eq:penlik}. 
When $K_0$ is known ($\lambda=0$ and $K_a=K=K_0$),
\eqref{eq:pen-pi-update} reduces immediately to the standard EM update
$\pi_k^{(t+1)}=n^{-1}\sum_{i=1}^{n}d_{ik}^{(t)}$ without pruning.
Across multiple initializations, candidate solutions are compared using the exact
penalized objective \eqref{eq:penlik}.

\emph{(b) Regression coefficients.} Because the penalty does not involve
$\bm{\beta}_k$, for each surviving component ($\pi_k^{(t+1)}>0$) the update
$\bm{\beta}_k^{(t+1)}$ solves the weighted estimating equation
\begin{align}\label{eq:beta-ee}
  &\sum_{i=1}^{n}
  d_{ik}^{(t)}\,w_i(\bm{\beta}_k)\,
  \left(y_i-\bm{x}_i^{\top}\bm{\beta}_k\right)\bm{x}_i=\bm{0},\\
 & w_i(\bm{\beta}_k)
  =\left|\tau-\mathbb{I}\!\left(y_i\le\bm{x}_i^{\top}\bm{\beta}_k\right)\right|
  =\begin{cases}
     \tau, & y_i>\bm{x}_i^{\top}\bm{\beta}_k,\\[2pt]
     1-\tau, & y_i\le\bm{x}_i^{\top}\bm{\beta}_k.
   \end{cases}\nonumber
\end{align}
Because $w_i(\bm{\beta}_k)$ depends on $\bm{\beta}_k$ through the indicator function,
\eqref{eq:beta-ee} has no closed-form solution and is solved via IRLS.
Initialized at a responsibility-weighted least-squares fit
$\tilde{\bm{\beta}}_k^{(t,0)}$, 
we iteratively update for $s=0,1,2,\ldots$, 
\begin{align}
\label{eq:irls}
  \tilde{\bm{\beta}}_k^{(t,s+1)}
  =\left[\bm{X}^{\top}\bm{W}_k^{(t,s)}\bm{X}\right]^{-1}
   \bm{X}^{\top}\bm{W}_k^{(t,s)}\bm{Y},
\end{align}
where $\bm{X}=(\bm{x}_1,\ldots,\bm{x}_n)^{\top}$,
$\bm{Y}=(y_1,\ldots,y_n)^{\top}$, and
$\bm{W}_k^{(t,s)}=\operatorname{diag}(d_{1k}^{(t)}\,w_1(\tilde{\bm{\beta}}_k^{(t,s)}),\ldots,d_{nk}^{(t)}\,w_n(\tilde{\bm{\beta}}_k^{(t,s)}))$.
We set $\bm{\beta}_k^{(t+1)}:=\tilde{\bm{\beta}}_k^{(t,s+1)}$ if 
$\|\tilde{\bm{\beta}}_k^{(t,s+1)}-\tilde{\bm{\beta}}_k^{(t,s)}\|<10^{-6}$.

\begin{algorithm}
\caption{Unified EM--IRLS estimation for MixER}
\label{alg:em}
\begin{algorithmic}%[1]
\State \textbf{Input:} expectile level $\tau\in(0,1)$, penalty parameter $\lambda\ge 0$, initial order $K_{\max}$ (with $K_{\max}=K$ when $\lambda=0$), and $\epsilon_n=\min\{10^{-6},[n\log\{\max(n,3)\}]^{-1}\}$.
\State Initialize $\bm{\theta}^{(0)}=(\bm{\pi}^{(0)\top},\bm{\beta}^{(0)\top},\bm{\sigma}^{(0)\top})^{\top}$ with $K_a=K_{\max}$ active components.
\Repeat\ for $t=0,1,2,\ldots$
  \State \textbf{E-step:} compute the posterior probabilities $d_{ik}^{(t)}$ from \eqref{eq:estep} for all active components $k=1,\ldots,K_a$.
  \State \textbf{M-step}, in the order $\bm{\pi}\to\bm{\beta}\to\bm{\sigma}$:
  \State \quad update $\pi_k^{(t+1)}$ via \eqref{eq:pen-pi-update}. If $\lambda>0$, prune components with $\pi_k^{(t+1)}<\max(10\epsilon_n,10^{-8})$, renormalize the surviving proportions, and update $K_a$.
  \State \quad for each surviving component, update $\bm{\beta}_k^{(t+1)}$ via the IRLS recursion \eqref{eq:irls}.
  \State \quad for each surviving component, update $\big(\sigma_k^{(t+1)}\big)^{2}$ via \eqref{eq:sigma-update} using $\bm{\beta}_k^{(t+1)}$.
\Until{the relative change in $\ell_p(\bm{\theta})$ %(or $\ell(\bm{\theta})$ when $\lambda=0$) 
is below $10^{-6}$ and the active set is stable. 
%or $300$ iterations are reached.
}
\State \textbf{Output:} estimated order $\hat{K}=\#\{k:\hat{\pi}_k>0\}$ and parameter estimates $\hat{\bm{\theta}}=\hat{\bm{\theta}}^{(t+1)}$.
\end{algorithmic}
\end{algorithm}

\emph{(c) Scale parameters.} Differentiating \eqref{eq:pen-Q} with respect to
$\sigma_k$ and evaluating residuals at the updated coefficient
$\bm{\beta}_k^{(t+1)}$ yields the closed-form update
\begin{align}\label{eq:sigma-update}
  \sigma_k^{(t+1)^{2}}
  =\frac{2\sum_{i=1}^{n}d_{ik}^{(t)}\,
    \Psi_\tau\!\left(y_i-\bm{x}_i^{\top}\bm{\beta}_k^{(t+1)}\right)}
   {\sum_{i=1}^{n}d_{ik}^{(t)}} ,
\end{align}
where the factor of $2$ matches the AND moment identity
$E[\Psi_\tau(e)]=\sigma^{2}/2$ established in Section~\ref{ss:model}.

Algorithm~\ref{alg:em} summarizes the complete estimation procedure. 
It reduces to
standard EM--IRLS estimation for fixed $K$ when $\lambda=0$ and $K_{\max}=K$,
and performs joint parameter estimation and order selection when $\lambda>0$
and $K_{\max}\ge K_0$.

\subsection{Tuning Parameter Selection and Classification}\label{ss:tuning}

The penalized estimator depends on the tuning parameter $\lambda$, 
which
governs the trade-off between model fit and component sparsity. 
Following \citet{huang2017}, 
we select $\lambda$ by minimizing a
BIC-type criterion. 
For each candidate $\lambda$, Algorithm~\ref{alg:em} yields the estimated order $\hat{K}=\hat{K}(\lambda)$ and parameter estimates
$\{\hat{\pi}_k,\hat{\bm{\beta}}_k,\hat{\sigma}_k\}_{k=1}^{\hat{K}}$, and we
define
\begin{align}\label{eq:bic}
  \mathrm{BIC}(\lambda)
  =-2\sum_{i=1}^{n}\log\!\left\{\sum_{k=1}^{\hat{K}}
   \hat{\pi}_k\,
   f_k\!\left(y_i\mid\bm{x}_i,\hat{\bm{\beta}}_k,\hat{\sigma}_k,\tau\right)\right\}
  +\{\hat{K}\,(p+2)-1\}\,\log n .
\end{align}
The term $\hat{K}(p+2)-1$ multiplying $\log n$ represents the effective
number of free parameters in a $\hat{K}$-component MixER model: 
each component
contributes $p$ regression coefficients and one scale parameter, 
while the
simplex constraint $\sum_{k=1}^{\hat{K}}\pi_k=1$ leaves $\hat{K}-1$ free
mixing proportions, giving $\hat{K}p+\hat{K}+(\hat{K}-1)=\hat{K}(p+2)-1$.
Weighting this parameter count by $\log n$ imposes the standard BIC
complexity penalty to guard against overfitting while preserving model-selection
consistency \citep{roederWasserman1997,keribin2000,wang2007,huang2017,chen2023}.
The optimal tuning parameter is $\hat{\lambda}=\arg\min\limits_{\lambda}\mathrm{BIC}(\lambda)$,
with corresponding estimated order $\hat{K}(\hat{\lambda})$.

In practice, we parameterize the tuning grid as $\lambda=a/\sqrt{n}$ over a
logarithmic spaced grid for $a$, consistent with Condition~(B3) in Section~\ref{s:asymp}. 
Starting from an upper bound $K_{\max}$ (set to $K_{\max}=5$ in our numerical studies),
we sweep $\lambda$ in increasing order using six initializations per grid
point, combining warm starts from the preceding solution with fresh random
starts, and retain the candidate maximizing \eqref{eq:penlik}.

Given the selected model, 
the posterior component membership probability of 
a new observation $(y^{\ast},\bm{x}^{\ast})$
in class $k$ is estimated by
$$
\hat{d}_k(\bm{x}^{\ast},y^{\ast})=\hat{\pi}_k f_k(y^{\ast}|\bm{x}^{\ast},\hat{\bm{\beta}}_k,\hat{\sigma}_k,\tau)\big/\sum_{j=1}^{\hat{K}}\hat{\pi}_j f_j(y^{\ast}|\bm{x}^{\ast},\hat{\bm{\beta}}_j,\hat{\sigma}_j,\tau).
$$
Then, 
$(y^{\ast},\bm{x}^{\ast})$ can be classified into latent subpopulations by the maximum a posterior
(MAP) rule, 
\begin{align}\label{eq:map-rule}
  k^{\ast}
  =\arg\max_{1\le k\le\hat{K}}\;
   \hat{\pi}_k\,
   f_k\!\left(y^{\ast}|\bm{x}^{\ast},\hat{\bm{\beta}}_k,\hat{\sigma}_k,\tau\right). 
\end{align}
This yields the hard-assignment within-class conditional $\tau$-expectile estimate 
$\bm{x}^{\ast^{\top}}\hat{\bm{\beta}}_{k^{\ast}}$, 
or the posterior-weighted estimate $\sum\limits_{k=1}^{\hat{K}}\hat{d}_k(\bm{x}^{\ast},y^{\ast})(\bm{x}^{\ast})^{\top}\hat{\bm{\beta}}_k$
when components overlap. 
Nevertheless,  
when $y^{\ast}$ is unobserved in out-of-sample prediction, 
its posterior probability cannot be evaluated. 
The marginal conditional $\tau$-expectile is 
instead obtained numerically from the
fitted conditional mixture density
$\sum\limits_{k=1}^{\hat{K}}\hat{\pi}_k f_k(\cdot\mid\bm{x}^{\ast},\hat{\bm{\beta}}_k,\hat{\sigma}_k,\tau)$. 
Please see more details in Section~\ref{ss:sim4}.

\section{Asymptotic Properties}
\label{s:asymp}

In this section, 
we first study the large-sample properties of the proposed estimator $\widehat{\bm\theta}$ in \eqref{eq:loglik} for a given $K$, 
and then establish  the model selection consistency of the proposed method \eqref{eq:penlik} for finite mixtures of expectile regressions \eqref{eq:component-expectile}. 

%Using the AND component density $f_k$ in \eqref{eq:component-density}, 
For a fixed number of $K$ class, 
we denote the mixture conditional density  \eqref{eq:component-density} and its logarithm by
\begin{align}\label{eq:Phi-phi}
  \Phi(\bm{\theta};y_i\mid\bm{x}_i)
  =\sum_{k=1}^{K}\pi_k\,
   f_k\!\left(y_i\mid\bm{x}_i,\bm{\beta}_k,\sigma_k,\tau\right),
  \qquad
  \phi(\bm{\theta};y_i\mid\bm{x}_i)=\log\Phi(\bm{\theta};y_i\mid\bm{x}_i).
\end{align}
Because the AND serves as a working likelihood rather than the true
data-generating error distribution, $\widehat{\bm{\theta}}$ is a
quasi-maximum-likelihood targeting the population maximizer
\begin{align}
\label{eq:estimand}
  \bm{\theta}_0
  =\arg\max_{\bm{\theta}\in\Theta}\;
   \operatorname{E}
   \!\left[\phi(\bm{\theta};Y\mid\bm{X})\right],
\end{align}
which $(Y,\bm{X})$ denotes a generic observation, leading to a misspecification-robust sandwich covariance structure
\citep{white1982,bollerslevWooldridge1992}. 
Under a correctly specified AND
mixture model,  
$\bm{\theta}_0$
coincides with the true latent-class $\tau$-expectile parameters and the information identity holds. 
Otherwise, under strong component separation, 
$\bm{\theta}_0$ likewise approaches the true component
$\tau$-expectile parameters even under error-distribution misspecification.
More generally, $\bm{\theta}_0$ is a pseudo-true parameter, 
because the posterior class weights depend on the entire working density. 

%In addition, the asymmetric weight $|\tau-\mathbb{I}(e\le 0)|$ has a jump discontinuity at $e=0$, so the observation-level log-density $\phi(\bm{\theta};y\mid\bm{x})$ is not twice continuously differentiable when a residual vanishes. As in asymmetric least squares \citep{neweyPowell1987}, whenever $Y\mid\bm{x}$ admits a conditional density with respect to Lebesgue measure, this kink occurs on a set of probability zero, leaving the expected criterion $\bm{\theta}\mapsto E[\phi(\bm{\theta};Y\mid\bm{x})]$ twice continuously differentiable. We therefore impose $C^2$ smoothness on the expected criterion together with a Donsker condition on the score class rather than pointwise twice continuous differentiability of $f_k$. 

\subsection{Fixed-Order Estimation}\label{ss:asymp-fixed}

We study the asymptotic properties of  $\widehat{\bm\theta}$ given a  fixed  $K$. 
To remove the simplex constraint on $\bm{\pi}$ and positivity constraints on
$\bm{\sigma}$, we define $\alpha_k=\log(\pi_k/\pi_K)$ for $k=1,\ldots,K-1$ and
$\zeta_k=\log\sigma_k$ for $k=1,\ldots,K$. The unconstrained reduced parameter
vector is
\begin{align}\label{eq:reduced-parameter}
 \bm{\vartheta}=(\alpha_1,\ldots,\alpha_{K-1},
 \bm{\beta}_1^\top,\ldots,\bm{\beta}_K^\top,
 \zeta_1,\ldots,\zeta_K)^\top\in\mathbb R^{K(p+2)-1}.
\end{align}
Define $g(\bm\vartheta)=\bm\theta$ as the 
%inverse log-ratio and log-scale
transformation, 
$\bm{\vartheta}_0=g^{-1}(\bm{\theta}_0)$, 
$\bm G_0=\partial g(\bm\vartheta_0)/\partial\bm\vartheta^\top$.
%All derivatives and nonsingularity conditions below are stated in these reduced coordinates.

\vspace{0.1in}

\noindent\textbf{Conditions A}
\begin{enumerate}
\item[(A1)] \emph{Sampling and design.} The observations
  $\{(Y_i,\bm{x}_i)\}_{i=1}^{n}$ are independent. The covariates are either
  fixed with $n^{-1}\sum_i \bm{x}_i\bm{x}_i^{\top}\to\bm{\Sigma}_{\bm{x}}$ positive
  definite, or independent and identically distributed with $E\|\bm{x}\|^{4}<\infty$ and $E[\bm{x}\bm{x}^{\top}]$
  positive definite. Moreover, the conditional distribution of $Y$ given
  $\bm{x}$ admits a density with respect to Lebesgue measure.
\item[(A2)] \emph{Parameter space.} $\Theta$ is compact, 
  $\pi_k\ge c_\pi>0$ and $0<c_\sigma\le\sigma_k\le C_\sigma<\infty$ for $k=1,\ldots,K$, and $\bm{\vartheta}_0$ lies in the interior of the
 reduced parameter space.
\item[(A3)] \emph{Identifiability.} The mixture is identifiable up to label permutation, with label switching resolved by an ordering constraint (such as ordering the intercepts as in Section~\ref{ss:model}), and no two components share the same $(\bm{\beta}_k,\sigma_k)$ \citep{hennig2000,wuYao2016}.
\item[(A4)] \emph{Unique maximizer.} 
Within the label-ordered parameter space $\Theta$, the expected working log-likelihood $E[\phi(\bm{\theta};Y\mid\bm{x})]$ attains a unique maximum at
  $\bm{\theta}_0$, so that
  $E[\phi(\bm{\theta};Y\mid\bm{x})-\phi(\bm{\theta}_0;Y\mid\bm{x})]\le 0$
with equality only at $\bm \theta = \bm{\theta}_0$.
\item[(A5)] 
\emph{Smoothness of the expected criterion and score regularity.}
  The map $\bm{\vartheta}\mapsto E[\phi(g(\bm{\vartheta});Y\mid\bm{x})]$ is
  twice continuously differentiable in a neighborhood of $\bm{\vartheta}_0$
  with nonsingular reduced-coordinate negative Hessian
  $\bm{B}=-\partial^2 E[\phi(g(\bm{\vartheta});Y\mid\bm{x})]/
  \partial\bm{\vartheta}\,\partial\bm{\vartheta}^{\top}\big|_{\bm{\vartheta}=\bm{\vartheta}_0}$.
  The score $\partial\phi(g(\bm{\vartheta}_0);Y\mid\bm{x})/\partial\bm{\vartheta}$
  has mean zero and finite covariance
  $\bm{A}=\mathrm{Var}[\partial\phi(g(\bm{\vartheta}_0);Y\mid\bm{x})/
  \partial\bm{\vartheta}]$, and the score class indexed by $\bm\theta $ is Donsker on a neighborhood of
  $\bm{\vartheta}_0$. 
  %(which implies asymptotic stochastic equicontinuity of the centered empirical score process).

\end{enumerate}

Condition~(A1) ensures that the law of large numbers and the central limit theorem apply and that residuals fall at the loss kink with probability zero \citep{neweyPowell1987,white1982}. Condition~(A2) prevents boundary
degeneracies arising from vanishing mixing proportions or collapsing scales, while
Conditions~(A3) and (A4) guarantee identifiability and a unique population target after label ordering. Condition~(A5) imposes $C^2$ regularity at the population level rather than observation-wise, justifying the quadratic expansion of the expected criterion and the sandwich covariance under the AND working likelihood.

\vspace{0.1in}
\begin{theorem}[Consistency and asymptotic normality]
    \label{thm:asn}
    \emph{Under Conditions {\rm (A1)--(A5)}, the
quasi-maximum-likelihood estimator in reduced coordinates satisfies:}
\begin{enumerate}
  \item[(i)] 
  \emph{(Consistency)} $\hat{\bm{\vartheta}}\xrightarrow{p}\bm{\vartheta}_0$.
  
  \item[(ii)] 
  \emph{(Asymptotic normality)}
    %\begin{align}\label{eq:asn}
      $\sqrt{n}\,(\hat{\bm{\vartheta}}-\bm{\vartheta}_0)
      \xrightarrow{\;\mathcal{D}\;}
      N\!\left(\bm{0},\;\bm{B}^{-1}\bm{A}\,\bm{B}^{-1}\right)$,
    %\end{align}
    \emph{with $\bm{A}$ and $\bm{B}$ defined in {\rm (A5)}. 
    }
\end{enumerate}
\end{theorem}
\noindent\textbf{Remark}. 
By the delta method, 
$\sqrt{n}\{g(\hat{\bm{\vartheta}})-g(\bm{\vartheta}_0)\}$ has asymptotic covariance $\bm{G}_0\bm{B}^{-1}\bm{A}\bm{B}^{-1}\bm{G}_0^\top$. 
Furthermore, under a correctly specified AND mixture model, $\bm{A}=\bm{B}$.  

In practice, 
the matrix $\bm{B}^{-1}\bm{A}\bm{B}^{-1}$ can be 
estimated in the reduced coordinates \eqref{eq:reduced-parameter} using
empirical outer product of the score vectors and a numerical derivative of the sample mean
score. 
Therefore,  one can obtain standard errors and confidence intervals in natural coordinates obtained via the delta method. 
%(evaluated in Section~\ref{ss:sim5}).
% When $K$ is selected from the data, these fixed-order intervals retain an oracle interpretation on the consistent-selection event and are not adjusted for post-selection uncertainty.

\subsection{Order Selection Consistency}\label{ss:asymp-select}

%We now allow the fitted order $K$ to exceed the true order $K_0$ and 
In this section, 
we establish order-selection consistency for the penalized estimator in Section~\ref{ss:em}. 
%Because redundant components have mixing proportions converging to zero, the positive lower bound on $\pi_k$ in Condition~(A2) is replaced by explicit rate conditions on the tuning sequences. Let $\Phi_0(y\mid\bm{x})=\Phi(\bm{\theta}_0;y\mid\bm{x})$ denote the working mixture density evaluated at the true $K_0$-component target $\bm{\theta}_0$. 
Following the locally conic parameterization of
\citet{dacunha1997},
with redundant indices
$k=1,\dots,K-K_0 ~(\pi_{0k}=0)$ and active indices
$a_j=K-K_0+j ~(j=1, \dots,K_0, \pi_{0a_j}>0)$, we introduce a scalar $\eta\ge0$ and set
\begin{align*}
  \pi_k&=\lambda_k\eta,
  &&k=1,\ldots,K-K_0,\\
  \pi_{a_j}&=\pi_{0a_j}+\rho_j\eta,
  &&a_j=K-K_0+j,\quad j=1,\ldots,K_0,
\end{align*}
with the active component parameters expanded as
$\bm{\beta}_{a_j}=\bm{\beta}_{0a_j}+\bm{\delta}_j\eta$ and
$\sigma_{a_j}=\sigma_{0a_j}+\Delta_j\eta$. Define the
direction vector by
\begin{align*}
  \bm\gamma=\big(\lambda_1,\ldots,\lambda_{K-K_0},
  \rho_1,\ldots,\rho_{K_0};
  (\bm{\beta}_k^\top,\sigma_k)_{k=1}^{K-K_0},
  \bm{\delta}_1^{\top},\ldots,\bm{\delta}_{K_0}^{\top},
  \Delta_1,\ldots,\Delta_{K_0}\big)^{\top},
\end{align*}
subject to the identification constraints
\begin{align}\label{eq:app-cone}
  &\sum_{k=1}^{K-K_0}\lambda_k+\sum_{j=1}^{K_0}\rho_j=0,
  \qquad \lambda_k\ge0,\nonumber\\
  &\sum_{k=1}^{K-K_0}\lambda_k^2+
    \sum_{j=1}^{K_0}\rho_j^2+
    \sum_{j=1}^{K_0}\|\bm{\delta}_j\|^2+
    \sum_{j=1}^{K_0}\Delta_j^2=1.
\end{align}

Under this parameterization, 
 and the penalized working log-likelihood \eqref{eq:penlik} can be written by 
\begin{align}
\label{eq:penlik-equiv}
Q_p(\bm\eta,\bm\gamma)=\sum_{i=1}^{n}\log\Phi(\bm\eta,\bm\gamma;Y_i\mid\bm{x}_i)
  -n\lambda\sum_{k=1}^{K}\!\left[\log(\epsilon_n+\pi_k)-\log\epsilon_n\right], 
\end{align}
where $\Phi(\bm\eta,\bm\gamma;y\mid\bm{x})$ 
is the reparameterization of the conditional mixture density. 

The following conditions are needed for the selection consistency of the proposed method.

\noindent\textbf{Conditions B}
\begin{enumerate}
\item[(B1)] Conditions (A1), (A3) and (A4) hold for  true $K_0$-component
  model with true mixing proportions $\pi_{0k}>0$ for $k=1,\ldots,K_0$, and the
  fitted order satisfies $K_0\le K\le K_{\max}$.
\item[(B2)] \emph{Smoothness and Donsker regularity.} The component densities
  and their first derivatives with respect to $(\bm{\beta}_k,\sigma_k)$, normalized by
  $\Phi_0(y\mid\bm{x})=
  \Phi(\bm{\theta}_0;y\mid\bm{x})$, 
  form a Donsker class with a square-integrable
  envelope,  
  %(verified in Lemma~\ref{lem:donsker}), 
  and the bracketing entropy of this
  class is of polynomial order in the parameter dimension.
\item[(B3)] \emph{Tuning rates.} For some constant $a>0$, the tuning parameter $\lambda$ and
  the vanishing sequence $\epsilon_n$ satisfy
  \begin{align*}
    \sqrt{n}\,\lambda\to a,
    \qquad
    \epsilon_n=o\!\left(n^{-1/2}/\log n\right).
  \end{align*}
\end{enumerate}

Condition~(B2) replaces pointwise twice continuous differentiability, which fails at
zero residuals. Because the asymmetric weight
$|\tau-\mathbb{I}(e\le 0)|$ has bounded variation, the normalized derivative
class remains Donsker by a standard bracketing-entropy argument \citep{vandervaart1998,dacunha1999}.

\par\medskip
\begin{theorem}[Order selection consistency]
    \label{thm:select}%\mbox{}\par\smallskip
    \emph{Assume that Conditions {\rm (B1)--(B3)} hold. 
    Then, for the penalized estimator $\widehat{\bm{\theta}}$ of 
    \eqref{eq:penlik},}
    \begin{enumerate}
  \item[(i)] 
  \emph{there exists a local maximizer $(\hat{\bm\eta},\hat{\bm\gamma})$
  for \eqref{eq:penlik-equiv} satisfying
    $\hat{\bm\eta}=O_p(n^{-1/2})$.}
  \item[(ii)] 
  \emph{$\widehat{K}\xrightarrow{P} K_0$. 
  %or equivalently,   $\hat{\pi}_k=0$ for all redundant components $k=K_0+1,\ldots,K$ with    probability tending to one.
  }
\end{enumerate}
\end{theorem}

Theorems~\ref{thm:select} shows that 
the proposed method in Section~\ref{ss:tuning} can select the number of mixture components consistently. 
%provide an oracle justification for the two-stage procedure in Section~\ref{ss:tuning}. %The penalized working likelihoodfirst recovers the true order $\hat{K}=K_0$ with probability tending to one, after which fixed-order inference applies on the event of correct selection.
%In finite samples, however, the resulting sandwich confidence intervals do not account for order-selection uncertainty and should not be interpreted as selection-adjusted intervals.

\section{Simulation Studies}\label{s:sim}

To evaluate the finite-sample performance of the proposed methodology, 
we conduct five Monte Carlo experiments 
to assess the parameter estimation accuracy
with known $K_0$, order selection with unknown $K_0$, robustness to error misspecification, covariate-only predictive accuracy and classification performance against competing methods, and fixed-order sandwich inference. All experiments are based on $R=1000$ replications.

\subsection{Design and Performance Measures}\label{ss:sim0}

Data are generated from a two-component MixER model
($K_0=2$) with $p=3$ covariates including the intercept. For each observation
$i$, we draw the latent indicator $Z_i$ with $P(Z_i=1)=0.45$ and
$P(Z_i=2)=0.55$, generate covariates $\bm{x}_i=(1,x_{i1},x_{i2})^{\top}$
with $x_{i1},x_{i2}\stackrel{\mathrm{iid}}{\sim}N(0,1)$, and set
\begin{align*}
  Y_i&=\bm{x}_i^{\top}\bm{\beta}_{Z_i}+e_i,\\[-2pt]
  \bm{\beta}_1&=(-2.0,\,1.2,\,-0.6)^{\top},\qquad
  \bm{\beta}_2=(2.0,\,-1.0,\,1.1)^{\top}.
\end{align*}
Under the well-specified design, component errors are drawn from
$e_i\sim\mathrm{AND}(0,\tau,\sigma_{Z_i})$,
with true scales $\sigma_1=0.5$ and $\sigma_2=0.7$, ensuring a zero
within-class $\tau$-expectile so that $\bm{\beta}_k$ is the true component
coefficient vector. 
%In Section~\ref{ss:sim3}, the AND error distribution is replaced by Gaussian, Student's $t$, or log-normal distribution, each  recentered to have zero $\tau$-expectile.
Unless otherwise noted, each fit applies the EM--IRLS algorithm of
Section~\ref{ss:em} with M-step update order $\bm{\pi}\to\bm{\beta}\to\bm{\sigma}$,
IRLS and EM tolerances of $10^{-6}$, and six random initializations,
retaining the candidate that maximizes the working log-likelihood
\eqref{eq:loglik} (or the penalized working log-likelihood \eqref{eq:penlik}
when $\lambda>0$). 
%For order selection in Section~\ref{ss:sim2}, we set $K_{\max}=5$ and $\epsilon_n=\min\{10^{-6},[n\log\{\max(n,3)\}]^{-1}\}$, and select $\lambda$ via the BIC-type criterion \eqref{eq:bic} over a nine-point logarithmically spaced grid $\lambda=a/\sqrt{n}$ with $a\in[0.5,5]$.

For any scaler parameter $\theta$ with estimates $\hat\theta^{(r)}$
($r=1,\ldots,R$), we report empirical bias $\overline{\hat\theta}-\theta$,
Monte Carlo standard deviation (SD), and root mean squared error
$\mathrm{RMSE}=\{R^{-1}\sum_r(\hat\theta^{(r)}-\theta)^2\}^{1/2}$, aligning
estimated component labels with the true labels via minimum Euclidean distance between component coefficient vectors. Class
recovery is measured by the adjusted Rand index (ARI), where $1$ indicates
perfect agreement, and order recovery by the empirical distribution of
$\hat K$ and the proportion of replications achieving $\hat K=K_0$. For
covariate-only prediction, we compute the fitted marginal conditional
$\tau$-expectile $\hat{\mu}_\tau(\bm{x})$ of each mixture model using test covariates alone and
evaluate the asymmetric squared loss
$\Psi_\tau(Y-\hat\mu_\tau(\bm{X}))$. ARI is reported separately as a
response-assisted classification diagnostic.

\subsection{Finite-Sample Accuracy with Known \texorpdfstring{$K$}{K}}\label{ss:sim1}

We first examine estimation accuracy when $K=K_0=2$ is known across sample sizes
$n\in\{200,400,800,1600\}$ and expectile levels
$\tau\in\{0.10,0.25,0.50,0.75,0.90\}$. Table~\ref{tab:sim1} reports empirical bias,
SD, and RMSE for all ten parameters at $n=800$. Empirical bias is negligible
throughout, with the largest absolute bias being $0.0045$ for $\sigma_2$ at
$\tau=0.90$. Across the five expectile levels, the average RMSEs across the six regression coefficients are
$0.0439$, $0.0349$, $0.0324$, $0.0352$, and $0.0439$. Because the standard
deviation of an $\mathrm{AND}(0,\tau,\sigma)$ random variable equals $1.573$, $1.133$, $1.000$, $1.133$, and
$1.573$ times its scale parameter $\sigma$ at these levels, dividing by these
dispersion factors yields nearly flat noise-normalized RMSEs of $0.0279$,
$0.0308$, $0.0324$, $0.0311$, and $0.0279$. The larger raw RMSEs in the tails
therefore reflect greater error dispersion in the data-generating process
rather than diminished estimation accuracy. Correspondingly, ARI is highest
at the center ($0.807$ at $\tau=0.50$) and lower at the extreme levels ($0.734$ at $\tau=0.10$ and
$0.685$ at $\tau=0.90$), where wider dispersion weakens class separation.

\begin{figure}[t]
\centering
\includegraphics[width=0.62\textwidth]{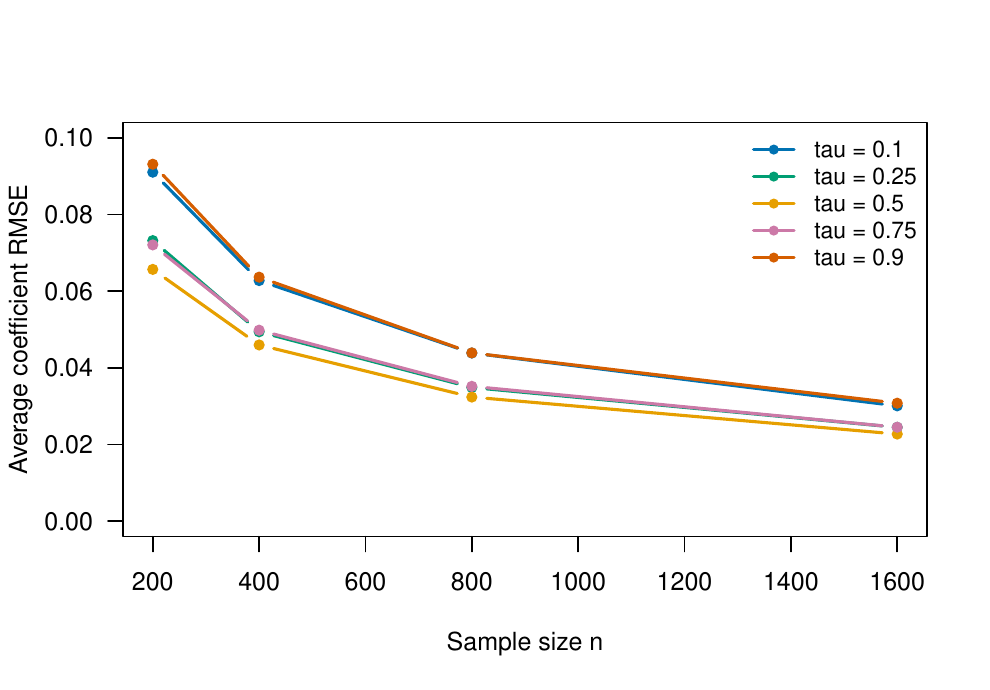}
\caption{Average RMSE of $\hat{\bm{\beta}}$ versus sample size $n$ across five
expectile levels.}
\label{fig:rmse}
\vspace{2pt}
\begin{flushleft}
\footnotesize
Note: Each curve corresponds to one expectile level
$\tau\in\{0.10,0.25,0.50,0.75,0.90\}$. The vertical axis shows the average
RMSE of the regression coefficient estimates $\hat{\bm{\beta}}$, and the horizontal
axis shows the sample size $n$.
\end{flushleft}

\end{figure}

Across sample sizes, the estimator displays clear $\sqrt{n}$-consistency. At
$\tau=0.90$, the average coefficient RMSE decreases from $0.0931$ at $n=200$ to
$0.0637$, $0.0439$, and $0.0308$ as $n$ doubles, keeping
$\mathrm{RMSE}\times\sqrt{n}$ nearly constant. Figure~\ref{fig:rmse} confirms
this monotone root-$n$-rate decay across all five expectile levels.

\begin{sidewaystable}[p]
\centering

\caption{Empirical bias, Monte Carlo SD, and RMSE across five
expectile levels ($n=800$, $K=2$, $R=1000$ replications).}
\label{tab:sim1}
\scriptsize
\setlength{\tabcolsep}{2.5pt}
\begin{tabular}{l *{15}{r}}
\toprule
& \multicolumn{3}{c}{$\tau=0.10$} & \multicolumn{3}{c}{$\tau=0.25$} & \multicolumn{3}{c}{$\tau=0.50$} & \multicolumn{3}{c}{$\tau=0.75$} & \multicolumn{3}{c}{$\tau=0.90$}\\
\cmidrule(lr){2-4}\cmidrule(lr){5-7}\cmidrule(lr){8-10}\cmidrule(lr){11-13}\cmidrule(lr){14-16}
Parameter & Bias & SD & RMSE & Bias & SD & RMSE & Bias & SD & RMSE & Bias & SD & RMSE & Bias & SD & RMSE\\
\midrule
$\beta_{1,1}=-2.0$ & $+0.0023$ & $0.0373$ & $0.0373$ & $+0.0023$ & $0.0301$ & $0.0302$ & $+0.0019$ & $0.0291$ & $0.0292$ & $-0.0025$ & $0.0315$ & $0.0316$ & $-0.0008$ & $0.0414$ & $0.0414$\\
$\beta_{1,2}=1.2$  & $-0.0027$ & $0.0391$ & $0.0391$ & $-0.0005$ & $0.0317$ & $0.0317$ & $+0.0007$ & $0.0289$ & $0.0289$ & $-0.0006$ & $0.0328$ & $0.0328$ & $-0.0021$ & $0.0410$ & $0.0410$\\
$\beta_{1,3}=-0.6$ & $+0.0002$ & $0.0391$ & $0.0391$ & $+0.0000$ & $0.0320$ & $0.0320$ & $+0.0010$ & $0.0281$ & $0.0281$ & $-0.0003$ & $0.0309$ & $0.0308$ & $+0.0017$ & $0.0413$ & $0.0413$\\
$\beta_{2,1}=2.0$  & $+0.0029$ & $0.0500$ & $0.0501$ & $+0.0004$ & $0.0376$ & $0.0376$ & $+0.0006$ & $0.0354$ & $0.0354$ & $-0.0022$ & $0.0380$ & $0.0381$ & $-0.0024$ & $0.0456$ & $0.0456$\\
$\beta_{2,2}=-1.0$ & $-0.0016$ & $0.0473$ & $0.0473$ & $0.0000$ & $0.0385$ & $0.0384$ & $+0.0019$ & $0.0363$ & $0.0363$ & $+0.0005$ & $0.0395$ & $0.0395$ & $-0.0011$ & $0.0472$ & $0.0471$\\
$\beta_{2,3}=1.1$  & $+0.0017$ & $0.0504$ & $0.0504$ & $-0.0003$ & $0.0395$ & $0.0394$ & $+0.0009$ & $0.0365$ & $0.0365$ & $+0.0002$ & $0.0385$ & $0.0385$ & $+0.0006$ & $0.0471$ & $0.0471$\\
$\pi_1=0.45$       & $+0.0003$ & $0.0200$ & $0.0199$ & $-0.0006$ & $0.0187$ & $0.0187$ & $+0.0003$ & $0.0183$ & $0.0183$ & $-0.0006$ & $0.0191$ & $0.0191$ & $-0.0014$ & $0.0208$ & $0.0208$\\
$\pi_2=0.55$       & $-0.0003$ & $0.0200$ & $0.0199$ & $+0.0006$ & $0.0187$ & $0.0187$ & $-0.0003$ & $0.0183$ & $0.0183$ & $+0.0006$ & $0.0191$ & $0.0191$ & $+0.0014$ & $0.0208$ & $0.0208$\\
$\sigma_1=0.5$     & $-0.0039$ & $0.0228$ & $0.0231$ & $-0.0038$ & $0.0210$ & $0.0213$ & $-0.0020$ & $0.0202$ & $0.0203$ & $-0.0029$ & $0.0208$ & $0.0210$ & $-0.0025$ & $0.0211$ & $0.0212$\\
$\sigma_2=0.7$     & $-0.0034$ & $0.0259$ & $0.0261$ & $-0.0022$ & $0.0256$ & $0.0257$ & $-0.0037$ & $0.0256$ & $0.0258$ & $-0.0025$ & $0.0259$ & $0.0260$ & $-0.0045$ & $0.0269$ & $0.0273$\\
\midrule
ARI & \multicolumn{3}{c}{$0.734$} & \multicolumn{3}{c}{$0.793$} & \multicolumn{3}{c}{$0.807$} & \multicolumn{3}{c}{$0.777$} & \multicolumn{3}{c}{$0.685$}\\
\bottomrule
\end{tabular}

\vspace{2pt}
\begin{flushleft}
\footnotesize
Note: True parameters are $\bm{\beta}_1=(-2.0,1.2,-0.6)^{\top}$,
$\bm{\beta}_2=(2.0,-1.0,1.1)^{\top}$, $\bm{\pi}=(0.45,0.55)^{\top}$, and
$\bm{\sigma}=(0.5,0.7)^{\top}$. Bias is the empirical bias
$\overline{\hat\theta}-\theta$, SD is the Monte Carlo standard deviation,
and RMSE is $\{R^{-1}\sum_r(\hat\theta^{(r)}-\theta)^2\}^{1/2}$. ARI is the
adjusted Rand index.
\end{flushleft}

\end{sidewaystable}

\subsection{Order Selection}\label{ss:sim2}

By treating $K$ as unknown, we evaluate the penalized EM-IRLS procedure
%initialized at $K_{\max}=5$ with BIC-tuned $\lambda$ 
at $\tau=0.75$ and
$n=800$.  
Specifically, we set $K_{\max}=5$ and
$\epsilon_n=\min\{10^{-6},[n\log\{\max(n,3)\}]^{-1}\}$, and select
$\lambda$ via the BIC-type criterion \eqref{eq:bic} over a nine-point logarithmically spaced
grid $\lambda=a/\sqrt{n}$ with $a\in[0.5,5]$.

\begin{table}%[htp]
\centering

\caption{Order selection frequencies at $\tau=0.75$ ($K_0=2, n=800$, $R=1000$ replications).}
\label{tab:sim2}
\scriptsize
\setlength{\tabcolsep}{2pt}
\begin{tabular}{l ccccc c}
\toprule
Method & $\hat K{=}1$ & $\hat K{=}2$ & $\hat K{=}3$ & $\hat K{=}4$ & $\hat K{=}5$ & \% correct\\
\midrule
Penalized likelihood (proposed) & $0$ & $1000$ & $0$ & $0$ & $0$ & $100.0$\\
Classical BIC over $K=1,\ldots,5$ & $0$ & $991$ & $7$ & $1$ & $1$ & $99.1$\\
\bottomrule
\end{tabular}
\vspace{2pt}
\begin{flushleft}
\footnotesize
Note: $K_0=2$, $K_{\max}=5$, $\tau=0.75$, $n=800$, and $R=1000$ replications. The proposed method uses the penalized working likelihood \eqref{eq:penlik} with BIC-tuned $\lambda$. Classical BIC selects the order by minimizing BIC over $K=1,\ldots,5$ after unpenalized working likelihood estimation.
\end{flushleft}
\end{table}

As observed from Table~\ref{tab:sim2}, 
the proposed penalized estimator recovers the true order $\hat K=2$ in all $1000$ replications
($100.0\%$). By contrast, classical BIC over $K=1,\ldots,5$ selects $\hat K=2$ in $991$ replications ($99.1\%$), $\hat K=3$ in seven,
$\hat K=4$ once, and $\hat K=5$ once. Although these results demonstrate
strong order recovery in this well-separated setting, they pertain to a single simulation configuration and do not imply uniform recovery across all regimes.

\subsection{Robustness to Error Misspecification}\label{ss:sim3}

In this section, 
we now consider robustness when the error distribution departs from the AND law. 
Fixing
$\tau=0.9$ and $n=800$, 
we compare five error distributions: 
well-specified
AND, Gaussian, Student's $t_5$ and $t_3$ (heavy tails), and log-normal
(skewed), each recentered to have zero within-class $\tau$-expectile. 
To ensure scale comparability across error distributions, each distribution is rescaled to match the working scale
$\{2E[\Psi_\tau(e)]\}^{1/2}=\sigma_k$.
\begin{table}%[htp]
\centering

\caption{Estimation and classification performance under error misspecification at $\tau=0.9$ ($n=800, R=1000$ replications). }
\label{tab:sim3}
\small
\begin{tabular}{l ccccc}
\toprule
Error distribution & MAB($\hat{\bm{\beta}}$) & RMSE($\hat{\bm{\beta}}$) &
MAB($\hat{\bm{\pi}}$) & RMSE($\hat{\bm{\pi}}$) & ARI\\
\midrule
AND (well specified) & $0.0014$ & $0.0439$ & $0.0014$ & $0.0208$ & $0.685$\\
Gaussian             & $0.0230$ & $0.0654$ & $0.0161$ & $0.0265$ & $0.683$\\
Student's $t_5$        & $0.0323$ & $0.1051$ & $0.0226$ & $0.0319$ & $0.706$\\
Student's $t_3$        & $0.0821$ & $0.8566$ & $0.0071$ & $0.0541$ & $0.719$\\
Log-normal (skewed)  & $0.0647$ & $0.2831$ & $0.0296$ & $0.0540$ & $0.690$\\
\bottomrule
\end{tabular}

\vspace{2pt}
\begin{flushleft}
\footnotesize
Note: MAB($\hat{\theta}$) denotes the mean absolute bias, averaged over the corresponding coefficient or mixing-proportion entries. RMSE is the root mean squared
error, and ARI is the adjusted Rand index.
\end{flushleft}

\end{table}

Table~\ref{tab:sim3} reports the mean absolute bias (MAB), RMSE, and ARI.
Under correct AND specification, coefficient MAB and RMSE are $0.0014$ and
$0.0439$, respectively. Misspecification introduces bias and inflates dispersion, raising
coefficient MAB to $0.0230$, $0.0323$, $0.0821$, and $0.0647$ for Gaussian,
$t_5$, $t_3$, and log-normal errors, respectively. Under $t_3$ errors, which
lack a finite fourth moment, coefficient RMSE reaches $0.8566$ because the
quadratic nature of the asymmetric squared loss amplifies extreme residuals.
For the mixing proportions, $t_3$ yields a smaller MAB than $t_5$ but a
larger RMSE, illustrating a bias--variance trade-off under heavy tails.
Although ARI remains between $0.683$ and $0.719$, hard classification
agreement can diverge from regression accuracy under heavy tails. Crucially,
these nonzero biases numerically confirm the pseudo-true parameter interpretation in
Section~\ref{ss:asymp-fixed}: under misspecification, AND quasi-likelihood
estimates need not coincide with the data-generating class-specific expectile coefficients.

\begin{figure}%[htp]
\centering
\includegraphics[width=0.62\textwidth]{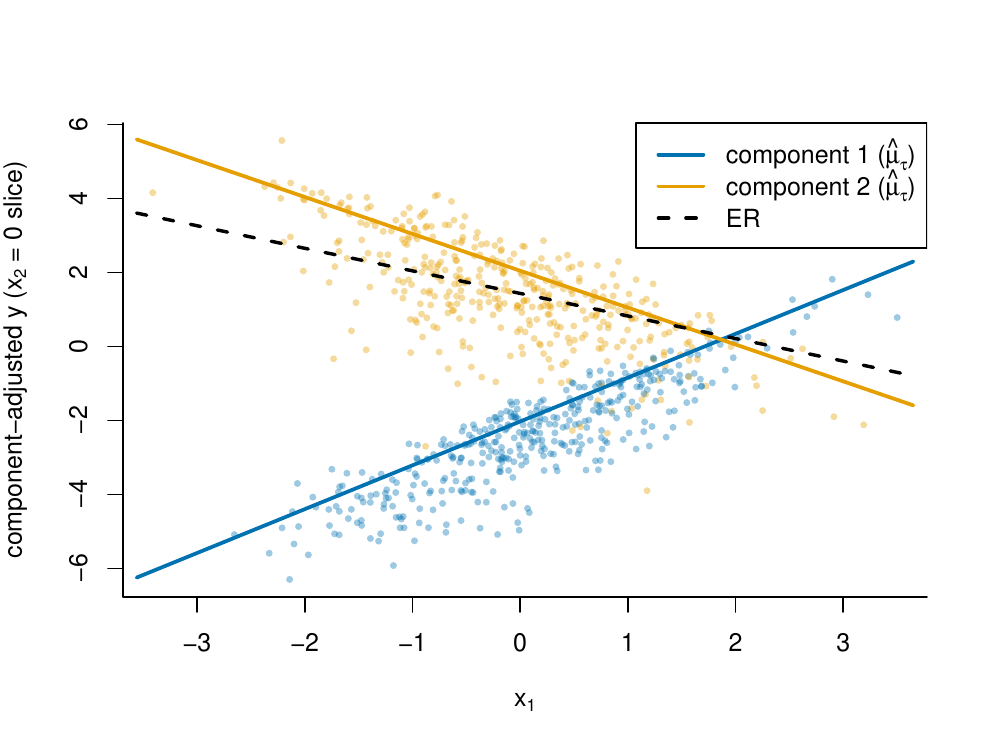}
\caption{Component expectile fits for a single simulated dataset at $\tau=0.90$.}
\label{fig:components}

\begin{flushleft}
\footnotesize
Note: The dataset is generated from the two-component design with $n=800$,
$p=3$ (including the intercept), and $\tau=0.9$. Points are colored by
their MAP-assigned latent class and projected onto the $x_2=0$ slice. Solid lines show the fitted MixER component expectiles, and the dashed line shows the single-component ER fit.
\end{flushleft}

\end{figure}

\subsection{Comparison with Competing Methods}\label{ss:sim4}

We next compare MixER against two natural benchmarks at $n=800$ across the
five expectile levels: (i) a single-component expectile regression (ER) at
the same level $\tau$, and (ii) a two-component Gaussian mixture regression model (Mean-mixture; equivalently, MixER fitted at $\tau=0.50$). Each method is trained on
one sample and evaluated on an independent test sample of equal size. For
both mixture models, the marginal conditional $\tau$-expectile is computed
numerically from test covariates alone, and all methods are scored by
held-out asymmetric squared loss.

Table~\ref{tab:sim4} shows that MixER achieves the lowest average loss at all
four noncentral expectile levels and matches Mean-mixture at $\tau=0.50$. Margins over
Mean-mixture are small ($0.0018$, $0.0004$, $0.0001$, and $0.0014$ at
$\tau=0.10,0.25,0.75,0.90$), and improvements over ER remain modest
($0.009$--$0.037$). Thus, covariate-only prediction yields modest gains rather
than the pronounced separation seen in response-assisted classification, where
MixER also attains slightly higher ARI than Mean-mixture away from
$\tau=0.50$. Figure~\ref{fig:components} illustrates this contrast on a single
replication: the two MixER component lines closely track the latent
subpopulations, whereas single-component ER averages across them and misses both trends.

\begin{table}%[htp]
\centering

\caption{Out-of-sample asymmetric squared loss and ARI at $n=800$ ($R=1000$ replications).}
\label{tab:sim4}
%\scriptsize
\setlength{\tabcolsep}{3pt}
\begin{tabular}{c c c c cc}
\toprule
 $\tau$ & MixER loss & Mean-mixture loss & ER loss & ARI (MixER) & ARI (Mean-mixture)\\
\midrule
0.10 & $1.4950\ (0.0021)$ & $1.4968\ (0.0021)$ & $1.5320\ (0.0021)$ & $0.7328$ & $0.7164$\\
0.25 & $2.5858\ (0.0033)$ & $2.5862\ (0.0033)$ & $2.6111\ (0.0033)$ & $0.7933$ & $0.7896$\\
0.50 & $3.1292\ (0.0040)$ & $3.1292\ (0.0040)$ & $3.1385\ (0.0041)$ & $0.8068$ & $0.8068$\\
0.75 & $2.3006\ (0.0035)$ & $2.3007\ (0.0035)$ & $2.3198\ (0.0035)$ & $0.7748$ & $0.7714$\\
0.90 & $1.2587\ (0.0020)$ & $1.2601\ (0.0020)$ & $1.2865\ (0.0020)$ & $0.6833$ & $0.6637$\\
\bottomrule
\end{tabular}

\vspace{2pt}
\begin{flushleft}
\footnotesize
Note: Loss columns report covariate-only out-of-sample asymmetric squared loss using test covariates alone, with Monte Carlo standard errors in parentheses. ARI columns report response-assisted classification diagnostics, where class assignments depend on both test covariates and test responses. Mean-mixture corresponds to the two-component Gaussian mixture regression (MixER at $\tau=0.50$).
\end{flushleft}

\end{table}

\subsection{Fixed-Order Sandwich Inference}\label{ss:sim5}

Finally, we evaluate the reduced-coordinate sandwich covariance estimator from
Theorem~\ref{thm:asn} under the well-specified two-component AND mixture with
known $K=2$, $n\in\{400,800\}$, and $R=1000$. Averaged across the six
regression coefficients, Table~\ref{tab:sandwich} reports Monte Carlo SD,
mean estimated sandwich standard error (SE), their ratio, and empirical coverage of nominal
$95\%$ Wald intervals. The SE/SD ratio lies between $0.968$ and $1.015$, and
empirical coverage ranges from $0.932$ to $0.952$, staying closest to the nominal 0.95 level
near the center and improving with $n$ in the tails. Together, these
simulation studies validate the finite-sample accuracy, order recovery, and
fixed-order inference of MixER under correct specification while delineating
its behavior under heavy-tailed misspecification and covariate-only
prediction.

\begin{table}%[htp]
\centering

\caption{Fixed-order sandwich standard errors and empirical converage ($K=2, R=1000$ replications).}
\label{tab:sandwich}
\small
\begin{tabular}{ccrrrr}
\toprule
$\tau$ & $n$ & MC SD & Mean sandwich SE & SE/SD & 95\% coverage\\
\midrule
0.10 & 400 & 0.0625 & 0.0606 & 0.969 & 0.932\\
0.10 & 800 & 0.0438 & 0.0430 & 0.981 & 0.939\\
0.25 & 400 & 0.0500 & 0.0493 & 0.985 & 0.941\\
0.25 & 800 & 0.0347 & 0.0348 & 1.001 & 0.947\\
0.50 & 400 & 0.0452 & 0.0454 & 1.004 & 0.952\\
0.50 & 800 & 0.0316 & 0.0320 & 1.015 & 0.952\\
0.75 & 400 & 0.0507 & 0.0492 & 0.971 & 0.937\\
0.75 & 800 & 0.0353 & 0.0348 & 0.987 & 0.943\\
0.90 & 400 & 0.0634 & 0.0614 & 0.968 & 0.936\\
0.90 & 800 & 0.0443 & 0.0432 & 0.975 & 0.942\\
\bottomrule
\end{tabular}

\vspace{2pt}
\begin{flushleft}
\footnotesize
Note: Results are based on $R=1000$ replications and are averaged over the six regression coefficients. MC SD is the Monte Carlo standard deviation, Mean sandwich SE is the average estimated sandwich standard error, SE/SD is their ratio, and 95\% coverage is the empirical coverage of nominal 95\% Wald intervals.
\end{flushleft}

\end{table}

\section{Empirical Application}\label{s:real}

We illustrate the proposed MixER methodology using the ethanol-fuel engine data analyzed by \citet{wuYao2016}. %To demonstrate the proposed methodology on real heterogeneous data, we analyze the ethanol-fuel engine dataset \citep{brinkman1981}, previously studied via mixtures of quantile regressions by \citet{wuYao2016}. 
The dataset consists of $88$ runs of a single-cylinder ethanol engine, where the response $Y_i$ is peak nitrogen oxide (NO) emission and the scalar covariate $X_i$ is the equivalence ratio measuring the richness of the air--ethanol mixture. At each expectile level
$\tau\in\{0.10,0.25,0.50,0.75,0.90\}$, we compare single-component expectile regression (ER) with MixER, both estimated under the AND working likelihood:
\begin{align*}
    &\mbox{Model 1 (ER)}:
    \mu_\tau(Y_i\mid\bm{x}_i)=\bm{x}_i^{\top}\bm{\beta},\\
    &\mbox{Model 2 (MixER)}:
    \mu_\tau(Y_i\mid\bm{x}_i,Z_i=k)=\bm{x}_i^{\top}\bm{\beta}_k,
    \quad k=1,\ldots,K,
\end{align*}
where $Z_i$ is the latent class indicator with
$P(Z_i=k\mid\bm{x}_i)=\pi_k$. In full-data fits, we set
$\bm{x}_i=(1,(X_i-\overline{X})/0.1)^{\top}$ so that each slope represents the
change in the conditional $\tau$-expectile per $0.1$-unit increase in equivalence ratio.

We assess both conditional density fit and within-component fit through five-fold cross-validation. The data are randomly partitioned into $L=5$
folds $D_l$ ($l=1,\ldots,L$) of nearly equal size. On each training set excluding $D_l$, we fit both models (selecting $\widehat{K}^{(-l)}$ for MixER via penalized EM--IRLS with BIC-tuned $\lambda$ starting from $K_{\max}=5$) and evaluate two out-of-fold metrics:
	\begin{itemize}
		\item [(i)]
		Total log-likelihood, $\operatorname{LLik}=\sum_{l=1}^L \operatorname{LLik}_l$, where
		\begin{align*}
    \operatorname{LLik}_l
    &=\sum_{i\in D_l}\log\!\left\{
      f\!\left(y_i-\bm{x}_i^{\top}\hat{\bm{\beta}}^{(-l)}
      \,\middle|\,\hat{\sigma}^{(-l)},\tau\right)\right\}
      &&\text{for ER},\\
    \operatorname{LLik}_l
    &=\sum_{i\in D_l}\log\!\left\{\sum_{k=1}^{\hat{K}^{(-l)}}
      \hat{\pi}_k^{(-l)}\,
      f_k\!\left(y_i\mid\bm{x}_i,\hat{\bm{\beta}}_k^{(-l)},
      \hat{\sigma}_k^{(-l)},\tau\right)\right\}
      &&\text{for MixER},
     \end{align*}
		with $f$ and $f_k$ denoting the AND densities in \eqref{eq:and-density} and
  \eqref{eq:component-density}, respectively.

		\item[(ii)]
		Total prediction error, $\operatorname{PE}=\sum_{l=1}^L \operatorname{PE}_l$, with
		$\operatorname{PE}_l=\sum_{i\in D_l} \Psi_\tau\left(y_i-\widehat{y}_i^{(-l)}\right)$,
		where $\widehat{y}_i^{(-l)}=\bm{x}_i^{\top}\widehat{\bm{\beta}}^{(-l)}$ for ER and $\widehat{y}_i^{(-l)}=\bm{x}_i^{\top}\widehat{\bm{\beta}}_{k_i^{\ast}}^{(-l)}$ for MixER under the MAP rule~\eqref{eq:map-rule}:
        $$
        k_i^{\ast}=\arg\max_{1\le k\le \widehat{K}^{(-l)}}\;
        \widehat{\pi}_k^{(-l)}\,f_k\!\left(y_i\mid\bm{x}_i, \widehat{\bm{\beta}}_k^{(-l)},\widehat{\sigma}_k^{(-l)},\tau\right).
        $$
        Because $k_i^{\ast}$ uses both $\bm{x}_i$ and $y_i$, PE for MixER serves as a response-assisted diagnostic of within-component fit rather than a purely covariate-only predictive loss.
	\end{itemize}

	\begin{table}%[htp]
		\centering
		\caption{Selected order and five-fold cross-validation comparison for the ethanol-fuel engine emissions data.}
		\label{tab:engine-perf}
		\small
		\begin{tabular}{cccccc}
			\toprule
			& & \multicolumn{2}{c}{LLik} & \multicolumn{2}{c}{PE}\\
			\cmidrule(lr){3-4}\cmidrule(lr){5-6}
			$\tau$ & $\hat K$ & \mbox{MixER} & ER & \mbox{MixER}  & ER\\
			\midrule
			0.10 & 2 & $-$113.50 & $-$130.14 & 14.88 &  22.10\\
			0.25 & 2 & $-$96.37 & $-$133.24 & 5.43 &  42.40\\
			0.50 & 2 & $-$98.36 & $-$136.77 & 7.08 &  57.29\\
			0.75 & 2 & $-$100.51 & $-$139.55 & 6.17 &  49.13\\
			0.90 & 2 & $-$102.74 & $-$140.34 & 3.32 &  28.00\\
			\bottomrule
		\end{tabular}
		\vspace{2pt}
		\begin{flushleft}
			\footnotesize
			Note: $\hat K$ is selected by the penalized EM--IRLS algorithm starting from $K_{\max}=5$ using all $88$ runs. Larger values indicate better fit for LLik, and smaller values indicate better within-component fit for PE.
		\end{flushleft}
	\end{table}

	Table~\ref{tab:engine-perf} reports the full-data selected orders and five-fold cross-validation metrics. Penalized EM--IRLS uniformly selects $\hat K=2$ on
	the full dataset across all five expectile levels. In cross-validation,
	$\widehat{K}^{(-l)}=2$ is selected in all five fold for $\tau\ge 0.25$ and in two of
	five folds at $\tau=0.10$. Across all levels, MixER substantially improves
	LLik over ER (for example, $-98.36$ versus $-136.77$ at $\tau=0.50$) and
	markedly reduces PE, indicating a much closer within-component fit to the conditional response
	distribution.

	\begin{table}%[!htb]
		\centering
		\caption{Full-data parameter estimates for MixER and ER on the ethanol-fuel engine emissions data.}
		\label{tab:engine-coef}
		\footnotesize
		\setlength{\tabcolsep}{4pt}
		\begin{tabular}{ccccccc}
			\toprule
			$\tau$ & $k$ & $\hat\pi_k$ & $\hat\beta_{0k}$ & $\hat\beta_{1k}$ & $\hat\sigma_k$  & Mean $X$\\
			\midrule
			0.10 & 1 & 0.564 (0.060) & 2.837 (0.206) & $-$0.800 (0.090) & 0.200 (0.031) & 1.066\\
			 & 2 & 0.436 (0.060) & 3.259 (0.062) & 0.872 (0.032) & 0.246 (0.036) & 0.743\\
			 & ER & - & 1.082 (0.084) & $-$0.015 (0.032) & 0.700 (0.038) & \\
			\addlinespace
			0.25 & 1 & 0.565 (0.073) & 2.936 (0.294) & $-$0.809 (0.134) & 0.273 (0.071) & 1.059\\
			 & 2 & 0.435 (0.073) & 3.269 (0.224) & 0.821 (0.093) & 0.346 (0.092) & 0.744\\
			 & ER & - & 1.467 (0.103) & $-$0.042 (0.044) & 0.967 (0.050) & \\
			\addlinespace
			0.50 & 1 & 0.565 (0.062) & 3.079 (0.172) & $-$0.829 (0.080) & 0.314 (0.047) & 1.051\\
			 & 2 & 0.435 (0.062) & 3.401 (0.232) & 0.813 (0.086) & 0.393 (0.065) & 0.737\\
			 & ER & - & 1.957 (0.119) & $-$0.057 (0.059) & 1.120 (0.053) & \\
			\addlinespace
			0.75 & 1 & 0.566 (0.059) & 3.240 (0.107) & $-$0.851 (0.048) & 0.292 (0.033) & 1.055\\
			 & 2 & 0.434 (0.059) & 3.567 (0.151) & 0.817 (0.057) & 0.355 (0.047) & 0.741\\
			 & ER & - & 2.518 (0.126) & $-$0.082 (0.081) & 1.034 (0.043) & \\
			\addlinespace
			0.90 & 1 & 0.564 (0.058) & 3.412 (0.143) & $-$0.876 (0.070) & 0.226 (0.022) & 1.055\\
			 & 2 & 0.436 (0.058) & 3.743 (0.172) & 0.827 (0.058) & 0.268 (0.031) & 0.741\\
			 & ER & - & 3.002 (0.105) & $-$0.112 (0.092) & 0.779 (0.033) & \\
			\bottomrule
		\end{tabular}
		\vspace{2pt}
		\begin{flushleft}
			\footnotesize
			Note: Fixed-order Sandwich standard errors (with $K$ fixed at $\hat K$) are shown in parentheses. Here $\hat{\beta}_{k,1}$ and $\hat{\beta}_{k,2}$ denote the estimated intercept and slope of component $k$ (and the single intercept and slope for ER). Mean $X$ is the average equivalence ratio among runs assigned to component $k$ by the MAP rule.
		\end{flushleft}
	\end{table}

\begin{figure}[!htb]
		\centering
		\includegraphics[width=\textwidth]{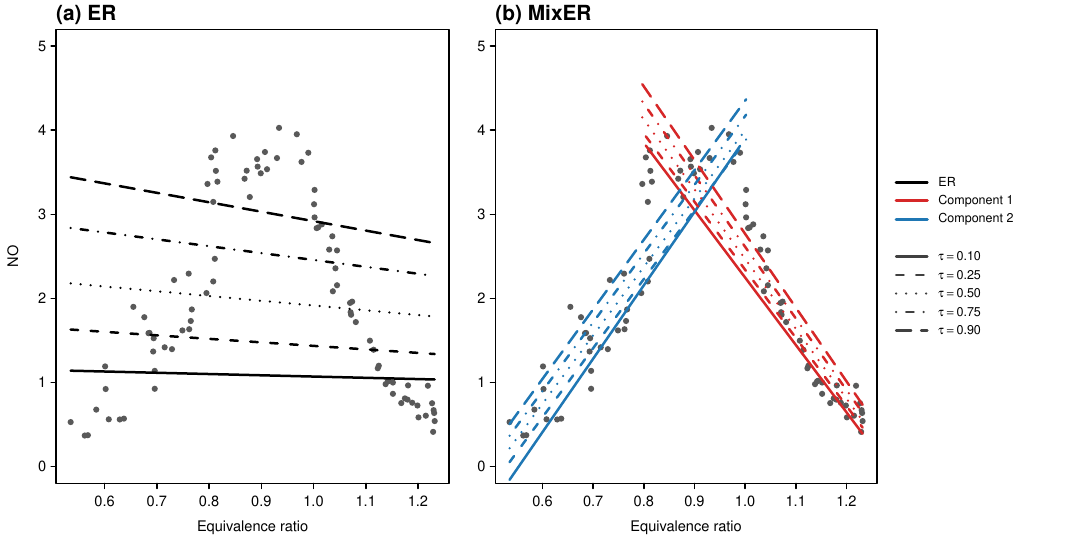}
		\caption{Fitted expectile lines for (a) ER and (b) MixER at $\tau\in\{0.10, 0.25, 0.50, 0.75, 0.90\}$ based on the estimates in Table~\ref{tab:engine-coef}.} 

        \label{fig:engine-comp}
   \vspace{2pt}
\begin{flushleft}
\footnotesize
Note: In panel~(b), each component line is plotted over the range of equivalence ratios observed among the runs assigned to that component by the MAP rule.
\end{flushleft}
       
	\end{figure}

	Table~\ref{tab:engine-coef} and Figure~\ref{fig:engine-comp} present the
	fitted expectile lines. The two MixER components cleanly recover the
	physical combustion regimes: component~1 ($\hat{\pi}_1=0.564$--$0.566$)
	captures the rich-mixture branch (mean equivalence ratio $1.051$--$1.066$),
	whereas component~2 ($\hat{\pi}_2=0.434$--$0.436$) captures the lean-mixture
	branch (mean equivalence ratio $0.737$--$0.744$). The conditional $\tau$-expectiles of NO emissions decrease by $0.800$--$0.876$ per
	$0.1$-unit increase in equivalence ratio on the rich branch and increase by
	$0.813$--$0.872$ on the lean branch, with all component slopes statistically
	significant at the $5\%$ level based on the fixed-order sandwich standard errors. By contrast, ER produces a nearly flat fit
	across the pooled data (slopes ranging from $-0.112$ to $-0.015$, none statistically significant
	at the $5\%$ level) with substantially inflated scale estimates ($0.700$--$1.120$).
	Consequently, MixER uncovers opposing regime-specific slopes and
	dispersions across all expectile levels that single-component ER fails to capture.

\section{Discussion}
\label{s:disc}

In this paper, we have developed a  finite mixture of expectile regressions (MixER) allowing for unobserved heterogeneity.  
We proposed a unified EM–iteratively reweighted least squares (EM–IRLS) algorithm for the mixing proportions and regression coefficients. 
We also establish the reduced-coordinate quasi-likelihood inference and order-selection consistency. 
Monte Carlo experiments and an empirical application 
demonstrate the good finite sample performance and the validity of the proposed method. 
%Our Monte Carlo experiments confirm the finite-sample estimation accuracy, order recovery,and fixed-order sandwich interval coverage of MixER under correct specification, while characterizing its behavior under error-distribution misspecification and covariate-only prediction. 
%In the ethanol-fuel engine emissions application, MixER uniformly identifies two physically meaningful combustion regimes on the full dataset, whereas five-fold cross-validation reveals fold-level order sensitivity at the extreme lower tail ($\tau=0.10$). 
%Moreover, our predictive comparisons demonstrate that substantial improvements in working likelihood or latent class separation do not automatically translate into large covariate-only predictive gains.

%One limitation of the proposed method concerns parameter interpretation under misspecification. 
%When the AND working likelood is misspecified, the quasi-likelihood target represents a pseudo-true parameter that need not coincide with the true latent-class expectile coefficients unless the components are well separated. 
There are several promising directions for future work. 
First, it would be interesting to develop post-selection inference procedures that account for order-selection uncertainty.  
Another interesting topic is to consider more robust asymmetric losses for heavy-tailed errors, or to model
covariate-dependent mixing proportions.  
Lastly, 
it is worth estimating MixER jointly across multiple expectile levels to borrow strength and enforce non-crossing. 

%%%%%%%%%%%%%%%%%%%%%%%%%%%%%%%%%%%%%%%%%%%%%%%%%%%%%%%%
\section*{Disclosure Statement}
The authors report there are no competing interests to declare.

\section*{Funding}
This work was supported by the National Natural Science Foundation of China (No.~72171192), the Natural Science Foundation of Fujian Province of China (No.~2023J011433) and the Shandong Provincial Social Science Planning Project (Grant No. 26CTJJ02).

\section*{Author contributions}

\textbf{Junjiang Zhong:} Data curation, Software, Writing - original draft, Formal analysis;
\textbf{Feipeng Zhang:} Conceptualization, Methodology, Writing – review \& editing, Validation;
\textbf{Weixin Yao:} Validation, Writing – review \& editing;
\textbf{Yuan Yu:} Writing – review \& editing, 
Formal analysis, Validation. 

\section*{Data and Code Availability}
The ethanol-fuel engine emissions dataset analyzed in Section 5 is publicly available in the R package \texttt{lattice}. The R code used to implement the proposed methodology and reproduce the numerical results is available from the corresponding author upon reasonable request and will be made publicly available upon publication.

\section*{Declaration of AI Use}
AI coding assistants (ChatGPT) were used for language editing, and coding assistance. The manuscript was drafted by the authors, and all methodological development, theoretical results, and interpretation of the findings are the work of the authors.

%%%%%%%%%%%%%%%%%%%%%%%%%%%%%%%%%%%%%%%%%%%%%%%%%%%%%%%%
\bibliographystyle{apalike}
\bibliography{ref_revised}

%%%%%%%%%%%%%%%%%%%%%%%%%%%%%%%%%%%%%%%%%%%%%%%%%%%%%%%%

%\newpage
\appendix
\section{Technical Proofs}\label{app:proofs}

Throughout, $\bm{\theta}_0$ denotes the population target \eqref{eq:estimand} (which coincides with the true
parameter vector under a correct specified AND mixture model), $K_0$ denotes the true
number of components, and $\Phi_0(y\mid\bm{x})=\sum_{k=1}^{K_0}\pi_{0k}
f_k(y\mid\bm{x},\bm{\beta}_{0k},\sigma_{0k},\tau)$ denotes the working mixture density evaluated at $\bm{\theta}_0$ (the data-generating mixture density under correct specification). Recall the mixture conditional density
$\Phi(\bm{\theta};y\mid\bm{x})$ and its logarithm
$\phi(\bm{\theta};y\mid\bm{x})=\log\Phi(\bm{\theta};y\mid\bm{x})$ from
\eqref{eq:Phi-phi}. Because the asymmetric normal distribution (AND) serves as a working
likelihood, $\hat{\bm{\vartheta}}$ is the reduced-coordinate
quasi-maximum-likelihood (an $M$-estimator) targeting $\bm{\theta}_0=g^{-1}(\bm{\vartheta}_0)$. Because the
observation level log-density has a kink where a residual vanishes, smoothness
is imposed on the expected criterion together with a Donsker condition on the score class.

\iffalse
\subsection*{A.1\quad Regularity Conditions}

The fixed-order proof relies on Conditions~(A1)--(A5) in
Section~\ref{ss:asymp-fixed}, which impose sampling and design, compactness,
identifiability, unique-maximizer, and population-level smoothness requirements in
the reduced parameterization. The order-selection proof relies on 
Conditions~(B1)--(B3) in Section~\ref{ss:asymp-select}, replacing the positive
lower bound on the mixing proportions in Condition~(A2) with explicit rate conditions for $\lambda$ and
$\epsilon_n$.
\fi

\subsection{ Proof of Theorem~\ref{thm:asn}}

\noindent\emph{(i) Consistency.}
By Conditions (A4), within the label-ordered parameter space $\Theta$, $\bm{\vartheta}_0$ uniquely maximizes the population contrast
$M(\bm{\vartheta})=E[\phi(g(\bm{\vartheta});Y\mid\bm{X})-
\phi(g(\bm{\vartheta}_0);Y\mid\bm{X})]\le 0$,
with equality only at $\bm{\vartheta}_0$. Compactness of
$\Theta$ in Condition~(A2) (and hence of the reduced parameter space), continuity of
$\phi(g(\bm{\vartheta});y\mid\bm{x})$ in $\bm{\vartheta}$, and the moment bounds in Condition (A1), yield a square-integrable envelope and hence a
uniform law of large numbers \citep[Example~19.8]{vandervaart1998},
\begin{align*}
  \sup_{\bm{\vartheta}}\left|
  \frac{1}{n}\sum_{i=1}^{n}\phi\!\left(g(\bm{\vartheta});Y_i\mid\bm{x}_i\right)
  -E\!\left[\phi\!\left(g(\bm{\vartheta});Y\mid\bm{x}\right)\right]
  \right|\xrightarrow{p}0.
\end{align*}
The argmax consistency theorem for $M$-estimators
\citep{vandervaart1998}, which remains valid in the misspecified
quasi-likelihood setting \citep{white1982}, therefore yields
$\hat{\bm{\vartheta}}\xrightarrow{p}\bm{\vartheta}_0$.

\medskip
\noindent\emph{(ii) Asymptotic normality.}
Let $\hat{\bm{u}}=\sqrt{n}(\hat{\bm{\vartheta}}-\bm{\vartheta}_0)$, which maximizes
\begin{align*}
  Q_n(\bm{u})
  =\sum_{i=1}^{n}\!\left[\phi\!\left(g(\bm{\vartheta}_0+n^{-1/2}\bm{u});Y_i\mid\bm{x}_i\right)
  -\phi\!\left(g(\bm{\vartheta}_0);Y_i\mid\bm{x}_i\right)\right].
\end{align*}
By Condition~(A5), the expected criterion $\bm{\vartheta}\mapsto E[\phi(g(\bm{\vartheta});Y\mid\bm{x})]$ is twice continuously differentiable at  $\bm{\vartheta}_0$ with zero gradient and Hessian $-\bm{B}$. Performing a second-order Taylor expansion of the expected
criterion around $\bm{\vartheta}_0$ and applying asymptotic stochastic
equicontinuity of the centered empirical score process (implied by the
Donsker condition in (A5), which handles the nonsmoothness on the
probability-zero kink set) yields, uniformly over compact sets in $\bm{u}$,
\begin{align}
\label{eq:app-quad}
  Q_n(\bm{u})=\bm{D}_n^{\top}\bm{u}-\tfrac12\,\bm{u}^{\top}\bm{B}\,\bm{u}+o_p(1),
  \qquad
  \bm{D}_n=\frac{1}{\sqrt{n}}\sum_{i=1}^{n}\bm{s}_i(\bm{\vartheta}_0),
\end{align}
where $\bm{s}_i(\bm{\vartheta}_0)
=\partial\phi(g(\bm{\vartheta}_0);Y_i\mid\bm{x}_i)/\partial\bm{\vartheta}$
\citep{vandervaart1998}. Because $\bm{B}$ is positive definite,
the argmax continuous mapping theorem implies
$\hat{\bm{u}}=\bm{B}^{-1}\bm{D}_n+o_p(1)$. Since the scores vectors $\bm{s}_i(\bm{\vartheta}_0)$ are independent with mean zero and variance $\bm{A}$, the Lindeberg--Feller central limit theorem gives
$\bm{D}_n\xrightarrow{\mathcal{D}}N(\bm{0},\bm{A})$, and Slutsky's lemma
yields
\begin{align*}
  \sqrt{n}(\hat{\bm{\vartheta}}-\bm{\vartheta}_0)
  \xrightarrow{\mathcal{D}}N\!\left(\bm{0},\,\bm{B}^{-1}\bm{A}\bm{B}^{-1}\right).
\end{align*}
Applying the delta method to the continuously differntiable inverse transformation $g(\cdot)$
gives asymptotic covariance $\bm{G}_0\bm{B}^{-1}\bm{A}\bm{B}^{-1}\bm{G}_0^{\top}$
for $\sqrt{n}\{g(\hat{\bm{\vartheta}})-g(\bm{\vartheta}_0)\}$, where
$\bm{G}_0=\partial g(\bm{\vartheta}_0)/\partial\bm{\vartheta}^{\top}$.
When the AND mixture model is correctly specified, the Bartlett identity yields
$\bm{A}=\bm{B}$, and the reduced-coordinate covariance simplifies to $\bm{B}^{-1}$. \hfill$\Box$

\subsection{ A Donsker Lemma}

For the order-selection analysis, 
%in Sections~A.3--A.4, 
we relabel the
components so that the redundant indices appear first ($k=1,\ldots,K-K_0$
with $\pi_{0k}=0$) and the active indices appear last
($a_j=K-K_0+j$, $j=1,\ldots,K_0$, with $\pi_{0a_j}>0$). Using the locally
conic direction vector $\gamma$ and unit-norm constraints \eqref{eq:app-cone}
defined in Section~A.4, we establish the following Donsker property.

\begin{appendixlemma}\label{lem:donsker}

\emph{Let $a_j=K-K_0+j$, write
$f_{0j}=f_{a_j}(Y\mid \bm x,\bm\beta_{0a_j},\sigma_{0a_j},\tau)$, and denote its first
derivatives with respect to $\bm{\beta}_{a_j}$ and
$\sigma_{a_j}$ evaluated at $(\bm{\beta}_{0a_j},\sigma_{0a_j})$ by
$\dot{f}_{\beta,0j}$ and $\dot{f}_{\sigma,0j}$, respectively.
Under
Conditions {\rm (B1)--(B2)}, the functional class}
\begin{align*}
  \mathcal{D}=\Bigg\{ d(\gamma;Y\mid \bm x)
  ={}&\sum_{j=1}^{K_0}\pi_{0a_j}\!\left[
   \bm{\delta}_j^{\top}\frac{\dot f_{\beta,0j}}{\Phi_0}
   +\Delta_j\frac{\dot f_{\sigma,0j}}{\Phi_0}\right]\\
  &+\sum_{j=1}^{K_0}\rho_j\frac{f_{0j}}{\Phi_0}
   +\sum_{k=1}^{K-K_0}\lambda_k
    \frac{f_k(Y\mid \bm x,\bm{\beta}_k,\sigma_k,\tau)}{\Phi_0}\Bigg\}
\end{align*}
\emph{indexed by $\gamma$ satisfying \eqref{eq:app-cone} is a Donsker class,
with bracketing entropy
$\log N_{[\,]}(\varepsilon,\mathcal{D},\|\cdot\|_{L_2(\Phi_0)})\lesssim pK\log(1/\varepsilon)$.}

\end{appendixlemma}

\medskip
\noindent\emph{Proof of Lemma~\ref{lem:donsker}.}
Under Conditions~(B1)--(B2), $\mathcal{D}$ satisfies conditions $P_0$ and $P_1$ of
\citet{dacunha1999} and \citet{keribin2000}. In particular, it admits a
$\Phi_0$-square-integrable envelope, and all linear coefficients defining $d(\gamma;Y\mid\bm{x})$ are
uniformly bounded by the norm constraints in \eqref{eq:app-cone}. On each of finitely many
regions, the component maps have bounded variation and therefore index a
VC-type class. Consequently,
\begin{align*}
 \log N_{[\,]}(\varepsilon,\mathcal{D},\|\cdot\|_{L_2(\Phi_0)})
   \lesssim pK\log(1/\varepsilon),
 \qquad
 \int_0^1\!\sqrt{\log N_{[\,]}(\varepsilon,\mathcal{D},\|\cdot\|_{L_2(\Phi_0)})}\,d\varepsilon<\infty.
\end{align*}
The bracketing central limit theorem then implies that $\mathcal{D}$ is
Donsker \citep{vandervaart1998}, matching Proposition~3.1 of \citet{dacunha1999}. \hfill$\Box$

\subsection{ Proof of Theorem~\ref{thm:select}}

\iffalse
Following the locally conic parameterization of
\citet{dacunha1997},
with redundant indices
$k=1,\dots,K-K_0 ~(\pi_{0k}=0)$ and active indices
$a_j=K-K_0+j ~(j=1, \dots,K_0, \pi_{0a_j}>0)$, we introduce a scalar $\eta\ge0$ and set
\begin{align*}
  \pi_k&=\lambda_k\eta,
  &&k=1,\ldots,K-K_0,\\
  \pi_{a_j}&=\pi_{0a_j}+\rho_j\eta,
  &&a_j=K-K_0+j,\quad j=1,\ldots,K_0,
\end{align*}
with the active component parameters expanded as
$\bm{\beta}_{a_j}=\bm{\beta}_{0a_j}+\bm{\delta}_j\eta$ and
$\sigma_{a_j}=\sigma_{0a_j}+\Delta_j\eta$. Define the
direction vector by
\begin{align*}
  \gamma=\big(\lambda_1,\ldots,\lambda_{K-K_0},
  \rho_1,\ldots,\rho_{K_0};
  (\bm{\beta}_k^\top,\sigma_k)_{k=1}^{K-K_0},
  \bm{\delta}_1^{\top},\ldots,\bm{\delta}_{K_0}^{\top},
  \Delta_1,\ldots,\Delta_{K_0}\big)^{\top},
\end{align*}
subject to the identification constraints
\begin{align}\label{eq:app-cone}
  &\sum_{k=1}^{K-K_0}\lambda_k+\sum_{j=1}^{K_0}\rho_j=0,
  \qquad \lambda_k\ge0,\nonumber\\
  &\sum_{k=1}^{K-K_0}\lambda_k^2+
    \sum_{j=1}^{K_0}\rho_j^2+
    \sum_{j=1}^{K_0}\|\bm{\delta}_j\|^2+
    \sum_{j=1}^{K_0}\Delta_j^2=1.
\end{align}

Under this parameterization, the conditional mixture density is denoted by
$\Phi(\eta,\gamma;y\mid\bm{x})$ and the penalized working log-likelihood \eqref{eq:penlik}
reads
\begin{align*}
Q_p(\eta,\gamma)=\sum_{i=1}^{n}\log\Phi(\eta,\gamma;Y_i\mid\bm{x}_i)
  -n\lambda\sum_{k=1}^{K}\!\left[\log(\epsilon_n+\pi_k)-\log\epsilon_n\right].
\end{align*}
\fi

Following Theorem~1 of \citet{huang2017}, the proof proceeds in two parts.

\medskip
\noindent\textbf{Part (i): Existence of an $O_p(n^{-1/2})$ local maximizer.}
Fix a large constant $C>0$ and evaluate $Q_p(\eta,\gamma)$ at $\eta=C/\sqrt{n}$. Define
\begin{align*}
 S_1&=\sum_{i=1}^n\{\log\Phi(\eta,\gamma;Y_i\mid\bm{x}_i)
       -\log\Phi_0(Y_i\mid\bm{x}_i)\},\\
 S_2&=-n\lambda\sum_{j=1}^{K_0}
 \{\log(\epsilon_n+\pi_k)-\log(\epsilon_n+\pi_{0k})\}.
\end{align*}
Because the penalty terms for redundant components are nonnegative, omitting them yields the
upper bound $Q_p(\eta,\gamma)-Q_p(0,\gamma)\le S_1+S_2$.
A second-order Taylor
expansion of $\log\Phi(\eta,\gamma;\cdot)$ around $\eta=0$, combined with
Lemma~\ref{lem:donsker} and the vanishing expectation of the normalized
second derivative, yields
\begin{align*}
  S_1=\left[\eta\sum_{i=1}^{n}\frac{\Phi'(0,\gamma;Y_i\mid\bm{x}_i)}{\Phi_0(Y_i\mid\bm{x}_i)}
  -\frac{\eta^2}{2}\sum_{i=1}^{n}\!\left(\frac{\Phi'(0,\gamma;Y_i\mid\bm{x}_i)}{\Phi_0(Y_i\mid\bm{x}_i)}\right)^{2}\right]
  \!\left(1+o_p(1)\right).
\end{align*}

By Lemma~\ref{lem:donsker}, the normalized localized score $n^{-1/2}\sum_{i=1}^n\Phi'(0,\gamma;Y_i\mid\bm{x}_i)/
\Phi_0(Y_i\mid\bm{x}_i)$ converges weakly as a process in $\gamma$ to a tight Gaussian
process and is therefore uniformly $O_p(1)$. Meanwhile, by the uniform law of large numbers
and identifiability under \eqref{eq:app-cone},
$n^{-1}\sum_{i=1}^{n}\{\Phi'(0,\gamma;Y_i\mid\bm{x}_i)/\Phi_0(Y_i\mid\bm{x}_i)\}^{2}$
converges uniformly in $\gamma$ to
$E[\{\Phi'(0,\gamma;Y\mid\bm{x})/\Phi_0(Y\mid\bm{x})\}^{2}]\ge c_0>0$ for
some constant $c_0>0$. Evaluating at $\eta=C/\sqrt{n}$ therefore yields
\begin{align*}
  S_1\le O_p(C)-\frac{c_0}{2}\,C^2\left(1+o_p(1)\right)
\end{align*}
uniformly in $\gamma$.
For $S_2$, the constraint \eqref{eq:app-cone} gives
$|\pi_{a_j}-\pi_{0a_j}|=|\eta\rho_j|\le C/\sqrt{n}$ for every
$j=1,\ldots,K_0$, while $\pi_{0a_j}>0$ is bounded away from zero. Under
$\sqrt{n}\,\lambda\to a$ in Condition~(B3), a first-order expansion gives
$|S_2|=O(n\lambda)\cdot O(C/\sqrt{n})=O(C)$. Choosing $C$ sufficiently large
ensures that the negative quadratic term $-\frac{1}{2}c_0 C^2$ dominates the
$O_p(C)$ terms uniformly over $\gamma$, so $Q_p(\eta,\gamma)<Q_p(0,\gamma)$ with probability tending to
one. Hence there exists a local maximizer $(\hat{\eta},\hat{\gamma})$ satisfying $\hat\eta=O_p(n^{-1/2})$.

\medskip
\noindent\textbf{Part (ii): Order selection consistency ($\hat{K}\xrightarrow{p}K_0$).}
It suffices to show that $\hat\pi_k=0$ for every redundant component $k=1,\ldots, K-K_0$ with probability
tending to one. Restrict attention to candidate maximizers in the $O_p(n^{-1/2})$ neighborhood
$0\le\eta\le C n^{-1/2}$.
First, suppose that some redundant index $k$ satisfied $Cn^{-1/2}\ge\pi_k>n^{-1/2}/\log n$.
Writing
$Q_p(\eta^\ast,\gamma^\ast)-Q_p(0,\gamma^\ast)\le S_1'+S_2'+S_3'$,
where $S_1'+S_2'=O_p(C^2)$ by the same argument as in Part~(i) and
$S_3'=-n\lambda[\log(\epsilon_n+\pi_k)-\log\epsilon_n]$, Condition~(B3) ($\sqrt{n}\lambda\to a>0$ and
$\epsilon_n=o(n^{-1/2}/\log n)$ implies
\begin{align*}
   |S_3'|=n\lambda\log\!\left(1+\frac{\pi_k}{\epsilon_n}\right)
  \ge \{a+o(1)\}\sqrt{n}\,\log\!\left(\frac{n^{-1/2}/\log n}{\epsilon_n}\right),
\end{align*}
which diverges faster than $\sqrt{n}$ and therefore dominates
$S_1'+S_2'=O_p(C^2)$. Consequently,
$Q_p(\eta^{\ast},\gamma^{\ast})<Q_p(0,\gamma^{\ast})$ with probability
tending to one, excluding all configurations with
$\pi_k\ge n^{-1/2}/\log n$.

It remains to consider $0<\hat{\pi}_k<n^{-1/2}/\log n$. Form the constrained Lagrangian $Q^\ast(\bm{\theta})=Q_p(\bm{\theta})-\xi(\sum_k\pi_k-1)$. 
For each $k=1,\ldots,K$,
\begin{align}\label{eq:app-grad}
  \frac{\partial Q^\ast(\bm{\theta})}{\partial\pi_k}
  =\sum_{i=1}^{n}\frac{f_k(Y_i\mid\bm{x}_i,\bm{\beta}_k,\sigma_k,\tau)}
   {\sum_{l=1}^K\pi_l f_l(Y_i\mid\bm{x}_i,\bm{\beta}_l,\sigma_l,\tau)}
   -\frac{n\lambda}{\epsilon_n+\pi_k}-\xi .
\end{align}
By the law of large numbers, the first term in \eqref{eq:app-grad} is
$O_p(n)$. For every active components $a_j~(j=1,\ldots,K_0)$, $\hat\pi_{a_j}=\pi_{0a_j}+O_p(n^{-1/2})\ge
\tfrac12\min_{1\leq m\leq K_0}\pi_{0a_m}>0$, so the penalty term is $O_p(n\lambda)=O_p(\sqrt{n})=o_p(n)$ and
the first-order optimal condition forces $\xi=O_p(n)$. By contrast, for any
redundant component with $0<\hat{\pi}_k<n^{-1/2}/\log n$, Condition~(B3)
implies $\epsilon_n+\hat{\pi}_k\le\{1+o(1)\}n^{-1/2}/\log n$, and hence
\begin{align*}
  \frac{1}{n}\!\left(\frac{n\lambda}{\epsilon_n+\hat{\pi}_k}\right)
  =\frac{\lambda}{\epsilon_n+\hat{\pi}_k}
  \ge \frac{\{a+o(1)\}n^{-1/2}}{\{1+o(1)\}n^{-1/2}/\log n}
  =\{a+o(1)\}\log n \to \infty.
\end{align*}
Thus the negative penalty term dominates both the $O_p(n)$ likelihood term and
$\xi=O_p(n)$ in \eqref{eq:app-grad}. making
$\partial Q^{\ast}(\hat{\bm{\theta}})/\partial\pi_k<0$ strictly for all
$0<\hat{\pi}_k<n^{-1/2}/\log n$ with probability tending to one. By the
Karush--Kuhn--Tucker conditions for the nonnegativity constraint
$\pi_k\ge 0$, no interior maximizer can exist in $(0,n^{-1/2}/\log n)$, which
forces the boundary solution $\hat{\pi}_k=0$ for every redundant $k=1,\dots,K-K_0$ with probability
tending to one. Consequently, $\hat{K}\xrightarrow{p}K_0$. \hfill$\Box$

%%%%%%%%%%%%%%%%%%%%%%%%%%%%%%%%%%%%%%%%%%%%%%%%%%%%%%%%%%%%%%%%%%%%%%

\end{document}